# Boltzmann Is All You Need

**Sai T. Reddy**

Department of Biosystems Science and Engineering, ETH Zurich, Basel, Switzerland
Botnar Institute of Immune Engineering (BIIE), Basel, Switzerland
Correspondence: sai.reddy@ethz.ch

## Abstract

Ludwig Boltzmann defined entropy as the logarithm of the number of microstates of a physical system (Boltzmann, *Wiener Berichte*, 1877)[1]. Seventy years later, Claude Shannon derived the same form, Shannon entropy, for message uncertainty (Shannon, *Bell System Technical Journal*, 1948)[2], and Edwin T. Jaynes established the convergence of thermodynamics and information theory by proving that maximizing Shannon entropy at a fixed mean energy yields the Boltzmann distribution (Jaynes, *Physical Review*, 1957)[3]. Deep learning implements this convergence: softmax attention is the Boltzmann distribution, and sequence negative log-probability has the form of a free energy. Here we apply computational thermodynamics, where thermodynamics and statistical mechanics provide the mathematical framework and neural networks estimate its parameters. Protein language models and large language models (LLMs) learn single-sequence energy landscapes and act as proposal generators, but score each sequence without a partner. When two molecules bind, the pair moves to lower free energy; selection under competition and uncertainty favors the lowest-energy partner, defining molecular specificity. Because lower free energy means higher probability, a matching question and answer move to lower semantic free energy; selection under competition and uncertainty defines semantic specificity, our proposed operational definition of intelligence, human or artificial, wherever a verifier determines correctness. This principle prescribes one architecture: pretrained models supply single-sequence landscapes, a contrastive encoder computes pairwise energies by scaled dot-product attention under symmetric InfoNCE, and a cross-attentive generative decoder synthesizes target-conditioned candidates. Previously we derived the Specificity Foundation Model (SFM) for molecular specificity[4–6]; here we derive the Thermodynamic Language Model (TLM) for semantic specificity. Extending directed evolution to ground-truth domains defines semantic engineering: a proposal generator produces candidates, a verifier screens them, and a TLM learns semantic specificity to select and generate solutions. Like positive and negative selection in adaptive immunity, verifier-coupled TLMs favor verified answers and reject off-target responses rather than reshaping single-sequence LLM landscapes, establishing a unified framework for predicting and designing molecular and semantic specificity.

# Contents

# 1 Introduction

Across physics, information theory, and choice theory, a single mathematical function converts state energies or compatibility scores into probabilities. Ludwig Boltzmann established that a system at thermal equilibrium occupies microstates with probability proportional to the exponential of their negative energy, defining thermodynamic entropy from the logarithm of the microstate count (Boltzmann, *Wiener Berichte*, 1877)[1]. Claude Shannon derived the identical functional form, Shannon entropy, for the uncertainty of a message across a channel (Shannon, *Bell System Technical Journal*, 1948)[2], and Edwin T. Jaynes proved that maximizing Shannon entropy subject to a fixed mean energy yields the Boltzmann distribution directly (Jaynes, *Physical Review*, 1957)[3]. Independently, R. Duncan Luce proved that this normalized exponential is the unique selection function in which relative odds between two candidates depend only on score differences and are independent of irrelevant alternatives in the pool (Luce, *Wiley*, 1959)[7]. Counting microstates, statistical inference under uncertainty, and thermodynamic selection thus converge on the Boltzmann distribution.

Deep learning converged independently on the mathematical forms of thermodynamics and thermodynamic selection. Hopfield formulated associative memory as an energy landscape whose local minima store patterns[8], and modern Hopfield networks proved that their update rule is identical to softmax attention[9]. Hinton and colleagues developed Boltzmann machines that sample from the Boltzmann distribution at a defined temperature[10], and diffusion models reverse non-equilibrium thermodynamic trajectories along learned energy gradients[11]. Transformer language models implement this same thermodynamic form: softmax attention is the Boltzmann distribution, and the cross-entropy loss minimized during training, the negative log-probability of a sequence, has the form of a free energy up to an additive constant[12–15].

Based on this convergence across thermodynamics, information theory, and deep learning, we formulate computational thermodynamics, in which the domain defines the problem, thermodynamics and statistical mechanics provide the mathematical framework, and a neural network estimates its parameters. Models trained to predict tokens, including protein language models (PLMs)[16–18] and large language models (LLMs), both masked and autoregressive[13–15,19], learn single-sequence energy landscapes from a database of sequence frequencies. LLMs thus act as proposal generators that produce plausible sequences, but they evaluate each sequence in isolation without a partner. Determining whether two entities belong together requires pairwise interaction energy and competition.

Molecules have physical free energy. When two molecules bind, the pair moves to lower free energy, and under competition and thermal fluctuations, equilibrium selection follows the Boltzmann distribution over binding free energies, defining molecular specificity. Previously, applying computational thermodynamics to molecular recognition, we established Molecular Recognition Computing (MRC) and derived the Specificity Foundation Model (SFM), realized across antibody-antigen, peptide-MHC, small molecule-protein, nucleic acid, and enzyme-substrate interactions[4–6,20–22]. Because lower free energy corresponds to higher probability, the same principle governs meaning without requiring any physical property of molecules. A matching question and candidate answer move to higher probability and lower semantic free energy, and under competition and uncertainty, maximum-entropy inference yields the Boltzmann distribution across candidates. Semantic selection under competition and uncertainty is therefore thermodynamic selection, defining semantic specificity, which we propose as an operational definition of intelligence, human or artificial, wherever an external verifier determines correctness.

Applying thermodynamic selection to semantic specificity prescribes the Thermodynamic Language Model (TLM). Pretrained LLMs supply frozen single-sequence energy landscapes; a trainable contrastive encoder computes pairwise interaction energies by scaled dot-product attention under symmetric contrastive learning (InfoNCE) with a learned temperature[12,23–25], aggregating equivalent verified answers into a semantic macrostate, or basin; and a cross-attentive generative decoder synthesizes candidates conditioned on the target representation. Together with a proposal generator and an external verifier, thermodynamic selection requires all of these components in one unified system, whereas existing contrastive encoders[25,26], energy-based models and transformers[27–29], joint-embedding architectures[30], and post-hoc semantic entropy[31] each implement subsets (Section 4).

Computational thermodynamics also connects language modeling directly to molecular engineering. In directed evolution, variant libraries are generated and screened with a binding assay acting as the verifier[32–34], providing verified binders and non-binders to train specificity models across combinatorial sequence spaces[35,36]. Semantic engineering applies this workflow to formal and scientific domains: a proposal generator, such as an LLM, a mutational operator, or a human, produces candidate answers, an external verifier, such as a code compiler, a mathematical proof verifier, or a human, screens them for correctness to generate training data, and a TLM learns semantic specificity to select candidates and generate new solutions. Current LLM workflows in mathematics and coding that generate candidate solutions and filter or reinforce them with verifiers[37–42] are direct instances of this screening step.

TLMs apply to domains with ground truth, which provides a stationary semantic landscape including code, mathematics, physics, chemistry, biology, and the engineering sciences, and not to subjective preference. Safety follows from the same principle: just as adaptive immunity pairs positive selection for target antigens with negative selection against self-antigens in B cell and T cell receptors to prevent autoimmunity[4,43–45], and drug safety requires target selectivity over off-targets[6,46], a verifier-coupled TLM uses positive and negative selection to favor verified answers and reject incorrect or off-target responses up to the verifier's error ceiling, whereas standard LLM alignment reshapes a single-sequence landscape without competitive selection[47–53]. Sections 2 to 8 derive the single-sequence landscapes, pairwise interactions, TLM architecture, semantic engineering workflow, safety bounds, and empirical measurement program of this framework.

## 2 Single-sequence energy landscapes

### 2.1 Free energy, probability, and the reference state

A physical system at thermal equilibrium distributes itself across the discrete microstates available to it. At constant temperature $T$ and pressure, each state $i$ carries a Gibbs free energy $G_i$ that measures how favorable that state is: the lower the free energy, the more frequently the state is occupied. The equilibrium probability $P(i)$ of observing the system in state $i$ follows the Boltzmann distribution[1,54]:

$$P(i) = \frac{\exp(-G_i / k_\mathrm{B}T)}{\sum_j \exp(-G_j / k_\mathrm{B}T)} \tag{1}$$

where $k_\mathrm{B}$ is Boltzmann's constant and the sum in the denominator, called the partition function and written $Z = \sum_j \exp(-G_j / k_\mathrm{B}T)$, runs over every accessible state $j$ in the ensemble. Because every state in the ensemble is divided by the same $Z$, the probabilities sum to one. Only differences in free energy between states have physical meaning: adding any constant $G_0$ to every $G_i$ multiplies both numerator and denominator of Eq. 1 by $\exp(-G_0 / k_\mathrm{B}T)$ and leaves every probability unchanged.

Read in the reverse direction, Eq. 1 converts a probability back into a free energy. Taking the natural logarithm of Eq. 1 and multiplying by $-k_\mathrm{B}T$ gives

$$-k_\mathrm{B}T \ln P(i) = G_i + k_\mathrm{B}T \ln Z = G_i - F \tag{2}$$

where $F = -k_\mathrm{B}T \ln Z$ is the free energy of the ensemble as a whole. Inverting a probability therefore does not return an absolute state energy $G_i$; it returns the free-energy difference $G_i - F$ relative to the reference state set by the ensemble. Within one ensemble, $F$ is the same constant for every candidate state and cancels in any comparison between two states $a$ and $b$, giving $\Delta G_{ab} = G_a - G_b = -k_\mathrm{B}T \ln[P(a) / P(b)]$.

Differences and rankings within a fixed pool are therefore exact, whereas probabilities normalized over two different pools carry different reference free energies $F$ and cannot be compared directly.

Applying Eq. 2 to a statistical model of sequences requires addressing the scale factor $k_{\mathrm{B}}T$. In a physical experiment, $T$ is measured independently with a thermometer, fixing $k_{\mathrm{B}}T$ in physical energy units such as kilocalories per mole. A sequence model with parameters $\theta$ assigns a probability $P_\theta(x)$ to a discrete sequence of tokens $x = (x_1, \ldots, x_L)$ without a physical thermometer, so the product $k_{\mathrm{B}}T$ is replaced by a positive scale parameter $\tau$:

$$\Delta G_{\mathrm{sem}}(x) = -\tau \ln P_\theta(x) \tag{3}$$

When $P_\theta(x)$ is normalized over the space of complete sequences so that $\sum_x P_\theta(x) = 1$, the model partition function equals unity ($Z = 1$ and $F = 0$), and $\Delta G_{\mathrm{sem}}(x)$ measures the free energy of sequence $x$ relative to that global normalization. For a biological sequence such as a protein, RNA, or DNA molecule, Eq. 3 defines a statistical sequence free energy; for a complete string of text, a mathematical derivation, or a computer program, we call $x$ a semantic microstate and $\Delta G_{\mathrm{sem}}(x)$ its semantic free energy, reserving unsubscripted $\Delta G$ for the general relation. Equation 3 asserts an identity of mathematical form and does not assume that a database of sequences is at physical thermal equilibrium or that $\Delta G_{\mathrm{sem}}$ carries physical units of heat; Note S2 sets out which steps below depend on domain assumptions and which are exact algebra. Across this paper, free energy is defined at three levels: a single token in its context, a complete single sequence (the single-sequence landscape derived below; Figure 1a), and an interacting pair of sequences under competition (Section 3; Figure 1b,c).

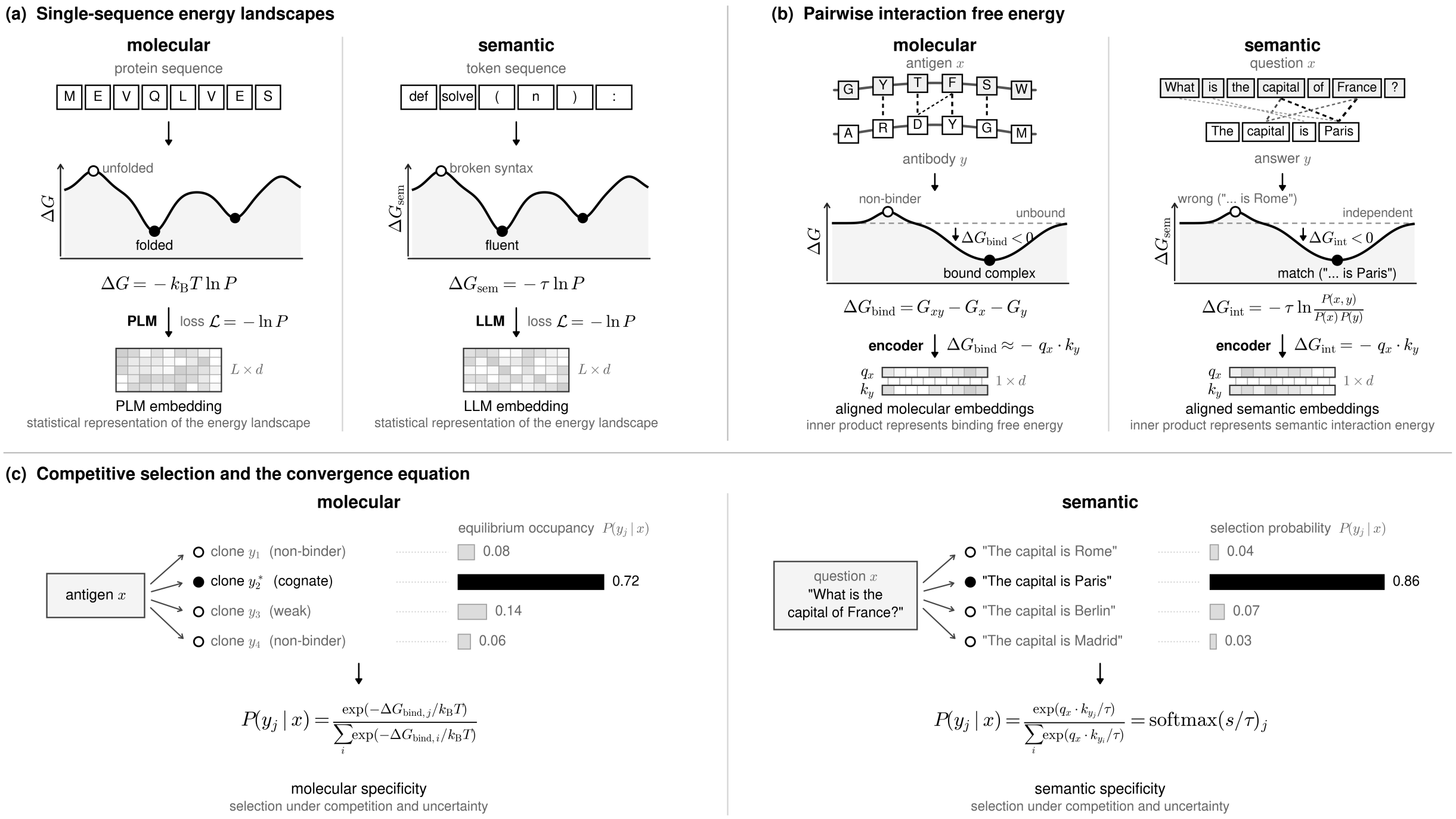

**Figure 1 | Single-sequence energy landscapes, pairwise interaction free energy, and competitive selection in molecular and semantic systems.** **(a)** Pretrained sequence language models, PLMs for proteins and LLMs for text or code, minimize token cross-entropy loss $\mathscr{L} = -\ln P$ to fit single-sequence (one-body) energy landscapes $\Delta G$ and $\Delta G_{\mathrm{sem}}$ (written up to the shared ensemble reference free energy $F$ of Eqs. 2 and 3, which cancels within a fixed pool). Sampling the landscape generates folded or fluent candidate proposals without reference to a partner, and the resulting $L \times d$ sequence embedding matrix provides a statistical representation of the single-sequence energy landscape. **(b)** Physical contacts between an antigen $x$ and cognate antibody $y$, and informational token couplings between a question $x$ and matching answer $y$, move the pair below the unbound or statistically independent baseline to a lower free-energy state ($\Delta G_{\mathrm{bind}} < 0$ or $\Delta G_{\mathrm{int}} < 0$, Eqs. 11 to 13), whereas non-binders and fluent wrong answers fail to lower free energy; trainable encoders project both partners into aligned $1 \times d$ vectors $q_x$ and $k_y$ whose negative inner product estimates the pairwise interaction energy (Eq. 15). **(c)** When multiple candidates $\{y_1, \ldots, y_M\}$ compete for the same target $x$, equilibrium occupancy and selection probability follow the convergence equation (Eqs. 9, 10, and 16), normalizing

Boltzmann weights across the competing pool to define molecular and semantic specificity.

## 2.2 Autoregressive language models and the chain rule

Sequence language models construct the energy of a complete string from token-level predictions in two ways, corresponding to autoregressive and masked training objectives. An autoregressive model appends an end-of-sequence token $x_{L+1} = \text{EOS}$ to a sequence $x = (x_1, \ldots, x_L)$ drawn from vocabulary $V$ (forming $V' = V \cup \{\text{EOS}\}$) so that probabilities sum to one across sequences of all finite lengths. By the chain rule of probability, the probability of the complete sequence factors exactly into a product of next-token conditionals[14,15]:

$$P_\theta(x) = \prod_{t=1}^{L+1} P_\theta(x_t \mid x_{<t}) \tag{4}$$

where $x_{<t} = (x_1, \ldots, x_{t-1})$ denotes the tokens preceding position $t$. At each position $t$, the network assigns a real-valued score $\ell_t(v \mid x_{<t})$ to every candidate token $v \in V'$ and converts those scores into conditional probabilities via a softmax over the vocabulary:

$$P_\theta(v \mid x_{<t}) = \frac{\exp(\ell_t(v \mid x_{<t}))}{\sum_{v' \in V'} \exp(\ell_t(v' \mid x_{<t}))} \tag{5}$$

Equation 5 has the exact form of Eq. 1 applied over candidate tokens at position $t$. In statistical mechanics, building the weight of a one-dimensional chain one site at a time, with each step carrying forward the state accumulated from earlier sites, is the transfer-matrix construction[54].

Autoregressive pretraining minimizes the cross-entropy loss summed across positions, $\mathcal{L}_{\text{AR}}(x) = -\sum_{t=1}^{L+1} \ln P_\theta(x_t \mid x_{<t})$. Substituting Eq. 4 into Eq. 3 turns the product of probabilities into an additive sum over positions:

$$\Delta G_{\text{sem}}(x) = -\tau \sum_{t=1}^{L+1} \ln P_\theta(x_t \mid x_{<t}) = \tau\, \mathcal{L}_{\text{AR}}(x) \tag{6}$$

Although each conditional in Eq. 5 carries its own prefix-dependent vocabulary normalizer, the chain rule guarantees that those per-position normalizers telescope into a single normalization over complete sequences ($\sum_x P_\theta(x) = 1$). Equation 6 therefore yields an exact single-sequence free energy sharing one global reference state across strings of any length. Minimizing cross-entropy loss in autoregressive PLMs such as ProGen[18] and autoregressive LLMs[14,15,19] directly fits this single-sequence energy landscape by lowering the free energy of sequences observed in the training database.

## 2.3 Masked language models and pseudo-likelihood

Masked language models, such as BERT for text[13] and ESM for proteins[16,17], predict tokens from bidirectional context rather than left-to-right prefixes. During training, a token at position $i \in \{1, \ldots, L\}$ is replaced by a mask symbol and predicted from all surrounding tokens $x_{\neg i}$ via a softmax over vocabulary $V$:

$$P_\theta(v \mid x_{\neg i}) = \frac{\exp(\ell_i(v \mid x_{\neg i}))}{\sum_{v' \in V} \exp(\ell_i(v' \mid x_{\neg i}))} \tag{7}$$

Each conditional probability defines a token free energy $\Delta G(v \mid x_{\neg i}) = -\tau \ln P_\theta(v \mid x_{\neg i})$ relative to the vocabulary normalizer at position $i$ in context $x_{\neg i}$, and minimizing the masked cross-entropy loss $\mathcal{L}_i = -\ln P_\theta(x_i \mid x_{\neg i}) = \Delta G(x_i \mid x_{\neg i}) / \tau$ lowers the free energy of the observed token in its context. Because the conditionals in Eq. 7 are normalized independently at each position and are not constrained to arise from a single joint distribution, summing their negative logarithms across all positions yields a pseudo-log-likelihood (PLL) energy[55–58]:

$$\Delta G_{\text{PLL}}(x) = -\tau \sum_{i=1}^{L} \ln P_\theta(x_i \mid x_{\neg i}) \tag{8}$$

The distinction between Eq. 6 and Eq. 8 determines where a masked model is exact and where it is approximate. When a single position $i$ is substituted from $x_i$ to an alternative token $v$ while holding the surrounding context $x_{\neg i}$ fixed, both alleles share the identical denominator in Eq. 7, so the local reference state cancels in the difference $\Delta\Delta G(i \rightarrow v) = \Delta G(v \mid x_{\neg i}) - \Delta G(x_i \mid x_{\neg i}) = -\tau\,[\ln P_\theta(v \mid x_{\neg i}) - \ln P_\theta(x_i \mid x_{\neg i})]$. In PLMs trained on evolutionary sequence databases, mutations that disrupt folding or function are rare in natural homologs and receive positive $\Delta\Delta G$, allowing zero-shot ranking of single-site mutations without experimental supervision[59,60], while the same pretrained representations support supervised transfer learning for protein engineering[61]. Across complete sequences with differing contexts or lengths, however, each term of Eq. 8 carries its own context-dependent offset: $\Delta G_{\mathrm{PLL}}(x)$ orders complete strings by plausibility[57], but $\exp(-\Delta G_{\mathrm{PLL}}(x) / \tau)$ does not sum to unity over sequence space and cannot be summed directly as a normalized Boltzmann weight across multi-sequence basins (Note S3).

### 2.4 Sequence models as proposal generators

In both autoregressive and masked architectures, the fitted single-sequence energy landscape reflects the selection process that populated the training database. Biological sequence repositories record evolutionary selection: observed proteins, RNAs, and regulatory elements persisted because organisms carrying them survived and reproduced, linking database frequency to folding stability and biological function[17,62]. Text and code corpora record human writing, editing, execution, and retention, processes that favor grammatical, conventional, and syntactically well-formed strings and favor factual or logical correctness to the extent that the underlying sources selected for it (Note S2). Because an autoregressive model defines both an exact single-sequence energy landscape (Eq. 6) and a sequential sampler (Eq. 4), drawing tokens step by step samples complete strings $x$ with probability $P_\theta(x) = \exp(-\Delta G_{\mathrm{sem}}(x) / \tau)$. Pretrained sequence language models therefore act as proposal generators that concentrate candidate proteins, proofs, or computer programs within low-free-energy regions of plausible form. Because the network's hidden states parameterize the conditional token log-probabilities minimized by the cross-entropy loss, the resulting sequence embedding matrix serves as a statistical representation of this single-sequence energy landscape (Figure 1a).

A single-sequence energy landscape is nonetheless a one-body quantity: it assigns a free energy $\Delta G_{\mathrm{sem}}(x)$ to one sequence in isolation, without reference to any partner. Low single-sequence free energy in an antibody sequence model indicates that a chain resembles natural antibodies that fold and express, not that it binds a particular viral antigen over competing targets. Likewise, low single-sequence semantic free energy $\Delta G_{\mathrm{sem}}(y)$ in an LLM indicates that a candidate response $y$ is fluent and well-formed, not that it correctly answers a specific question $x$ better than competing candidate responses. Even when a question $x$ is prepended as a prompt so that telescoping token conditionals define $P_\theta(y \mid x)$ over complete continuations $y$, that conditional reflects unverified corpus co-occurrence without negative selection against fluent false continuations, explicit normalization over a finite competitor pool, or reverse normalization across competing questions. Determining whether two sequences belong together under competition requires calibrated pairwise interaction energy.

## 3 Pairwise interaction energy and competitive selection

### 3.1 The convergence equation and competitive selection

Single-sequence energy landscapes evaluate isolated candidates, whereas molecular recognition and semantic specificity govern which candidate is selected for a given partner out of a pool of alternatives. According to the second law of thermodynamics, a physical system at constant temperature $T$ and pressure evolves to equilibrium by maximizing total entropy, which minimizes total Gibbs free energy. Expressed across discrete competing states, the mathematical expression of the second law of thermodynamics at thermal equilibrium is the Boltzmann distribution[1,3,63]. When a target molecule encounters a finite pool of $M$ candidate partner molecules at equal concentrations, forming a complex with candidate $j$ changes the free energy by $\Delta G_j$ relative to the unbound state. Writing $s_j = -\Delta G_j$ for the compatibility score (so that lower free energy corresponds to higher compatibility) and $\tau = k_{\mathrm{B}}T$ for the temperature scale, the equilibrium probability of selecting candidate $j$ takes the identical form in statistical mechanics and in deep learning[4,5,12]:

$$P(j) = \frac{\exp(-\Delta G_j / k_{\mathrm{B}}T)}{\sum_{i=1}^{M} \exp(-\Delta G_i / k_{\mathrm{B}}T)} = \frac{\exp(s_j / \tau)}{\sum_{i=1}^{M} \exp(s_i / \tau)} = \mathrm{softmax}(s / \tau)_j \tag{9}$$

The first ratio is the Boltzmann distribution over binding free energies; the second and third are the temperature-scaled softmax function used throughout deep learning. Because separate fields use separate names for one mathematical identity, obscuring results shared across them, we term Eq. 9 the convergence equation[5]. Coupled with translation invariance ($s_i \mapsto s_i + c$, Section 2.1), Luce's choice axiom also makes Eq. 9 unique: it is the only selection rule satisfying positivity ($P(j) > 0$), normalization ($\sum_j P(j) = 1$), unrestricted real domain ($s_j \in \mathbb{R}$), strict rank preservation ($s_a > s_b \Rightarrow P(a) > P(b)$), independence of irrelevant alternatives (relative odds $P(a) / P(b)$ independent of third candidates), and translation invariance so that odds $\exp[(s_a - s_b) / \tau]$ depend only on score differences[7] (Note S1). Alternative normalizations, such as dividing sigmoid outputs by their sum, satisfy independence of irrelevant alternatives but violate translation invariance by making relative odds depend on absolute score offsets[5].

Nothing in the derivation of Eq. 9 depends on the candidates being molecules rather than strings of text. Let $x$ be a question, theorem statement, or problem specification, and let $\{y_1, \ldots, y_M\}$ be a pool of competing candidate responses, such as answers, proofs, or programs. Each paired string $(x, y_j)$ is a semantic complex carrying a pairwise semantic free energy $\Delta G_{\mathrm{sem}}(x, y_j)$. Under maximum-entropy inference at a fixed expected semantic free energy across the candidate pool, the selection probability of candidate $y_j$ given $x$ follows the convergence equation:

$$P(y_j \mid x) = \frac{\exp(-\Delta G_{\mathrm{sem}}(x, y_j) / \tau)}{\sum_{i=1}^{M} \exp(-\Delta G_{\mathrm{sem}}(x, y_i) / \tau)} \tag{10}$$

Equation 10 separates single-pair affinity from competitive specificity. Affinity is the free energy $\Delta G_{\mathrm{sem}}(x, y_j)$ of one complex in isolation, whereas specificity is selection probability and rank normalized against the partition function $Z(x) = \sum_{i=1}^{M} \exp(-\Delta G_{\mathrm{sem}}(x, y_i) / \tau)$ of all competing candidates in the pool (Figure 1c). Changing the competitors in the denominator changes $Z(x)$ and alters which candidate is selected without changing any single-pair free energy.

## 3.2 Pairwise interaction free energy and pointwise mutual information

In experimental biophysics, the binding free energy $\Delta G_{\mathrm{bind}}(A, B)$ of a molecular complex $AB$ is measured as the difference between the free energy of the bound complex and the sum of the free energies of the two separated partners:

$$\Delta G_{\mathrm{bind}}(A, B) = G_{AB} - G_A - G_B \tag{11}$$

Arbitrary reference-state offsets in $G_A$ and $G_B$ cancel in Eq. 11 because the same atoms appear in the bound complex and in the separated molecules, making $\Delta G_{\mathrm{bind}}$ experimentally measurable where absolute free energies are not. The semantic free energy $\Delta G_{\mathrm{sem}}(x, y)$ of a question $x$ paired with a candidate answer $y$ decomposes in the same way into the two single-sequence free energies of Section 2 plus a pairwise interaction free energy $\Delta G_{\mathrm{int}}(x, y)$:

$$\Delta G_{\mathrm{sem}}(x, y) = \Delta G_{\mathrm{sem}}(x) + \Delta G_{\mathrm{sem}}(y) + \Delta G_{\mathrm{int}}(x, y) \tag{12}$$

Here $\Delta G_{\mathrm{sem}}(x)$ and $\Delta G_{\mathrm{sem}}(y)$ are one-body terms that depend on each string alone, and $\Delta G_{\mathrm{int}}(x, y)$ is the two-body term containing all energetic coupling specific to the pair. Rearranging Eq. 12 and substituting Eq. 3 under a joint probability distribution $P_\theta(x, y) = P_\theta(x)\, P_\theta(y \mid x)$ yields an explicit estimator for the interaction term:

$$\Delta G_{\mathrm{int}}(x, y) = \Delta G_{\mathrm{sem}}(x, y) - \Delta G_{\mathrm{sem}}(x) - \Delta G_{\mathrm{sem}}(y) = -\tau \ln \frac{P_\theta(x, y)}{P_\theta(x)\, P_\theta(y)} \tag{13}$$

Under an exact autoregressive factorization (Eqs. 4 and 6), Eq. 13 equals $-\tau$ times the pointwise mutual information (PMI) between $x$ and $y$, measuring the free energy of association against statistical independence as the reference state[24,64]. Equations 12 and 13 clarify what single-sequence and pairwise terms can and cannot rank. Within a single fixed question $x$, $\Delta G_{\text{sem}}(x)$ is constant across all candidates and cancels in Eq. 10, leaving $\Delta G_{\text{sem}}(y_j) + \Delta G_{\text{int}}(x, y_j)$. A one-body score $\Delta G_{\text{sem}}(y_j)$ can therefore separate well-formed candidates from syntactically broken ones within a pool, but because $\Delta G_{\text{sem}}(y_j)$ is blind to $x$, it assigns identical scores to a candidate across all questions and fails both when wrong candidates are equally well-formed and when retrieving which question $x$ a candidate $y$ answers. For example, for the question "What is the capital of France?", the candidate answers "The capital is Paris" and "The capital is Rome" carry comparably low single-sequence semantic free energies $\Delta G_{\text{sem}}(y)$ because both strings are fluent and well-formed in isolation, whereas only the matching pair achieves favorable pairwise interaction free energy $\Delta G_{\text{int}}(x, y) < 0$ (Figure 1b). Moreover, evaluating Eq. 13 by concatenating $x$ and $y$ inside an untrained single-sequence LLM requires a separate joint forward pass for every candidate pair, introduces order-dependent boundary artifacts, and lacks contrastive calibration against plausible failing answers. Because Eq. 12 separates one-body plausibility from two-body interaction, pretrained language models can remain frozen to supply the single-sequence representations while trainable parameters estimate $\Delta G_{\text{int}}(x, y)$ directly, matching the division of labor between a PLM and SFM[5,6].

Whereas Eq. 13 measures the total interaction of a complete pair, the biophysical double-mutant cycle resolves how interaction energy is distributed across individual positions or components[65]. Let $\Delta\Delta G_a$ and $\Delta\Delta G_b$ denote the free-energy changes upon perturbing site $a$ and site $b$ individually, and let $\Delta\Delta G_{ab}$ denote the change upon introducing both perturbations together. Their pairwise coupling (epistasis) is the closure defect of the four-state cycle:

$$\varepsilon_{ab} = \Delta\Delta G_{ab} - \Delta\Delta G_a - \Delta\Delta G_b \tag{14}$$

Every shared reference offset cancels across Eq. 14, and $\varepsilon_{ab} = 0$ whenever the two perturbations act additively. Comprehensive mutational studies of protein interfaces and domains show that most site pairs couple weakly around zero while a sparse tail of direct contacts and allosterically linked positions couples strongly[66–68]. Evaluating Eqs. 13 and 14 across candidate pairs against randomly re-paired nulls provides a direct measurement of structured interaction in any semantic domain.

### 3.3 Contact decomposition and softmax attention

Biomolecular binding occurs across a finite set of intermolecular contacts, such as antibody complementarity-determining region (CDR) residues engaging antigen epitope residues or transcription factor side chains contacting DNA bases[4,69–71]. To the extent that pairwise interaction free energy decomposes additively across $d$ contact features, $\Delta G_{\text{int}}(x, y_j)$ is a negative inner product of feature vectors from each partner:

$$\Delta G_{\text{int}}(x, y_j) = -\sum_{p=1}^{d} q_{x,p}\, k_{y_j,p} = -q_x \cdot k_{y_j} \tag{15}$$

where $q_x \in \mathbb{R}^d$ encodes query contact features of $x$ and $k_{y_j} \in \mathbb{R}^d$ encodes key contact features of candidate $y_j$, giving compatibility score $s(x, y_j) = q_x \cdot k_{y_j} = -\Delta G_{\text{int}}(x, y_j)$. For candidates of matched one-body plausibility (or under contrastive normalization against the marginal $P(y)$, Section 4.3), substituting this bilinear interaction score into the convergence equation (Eq. 9) gives

$$P(y_j \mid x) = \frac{\exp\left(q_x \cdot k_{y_j} / \tau\right)}{\sum_{i=1}^{M} \exp\left(q_x \cdot k_{y_i} / \tau\right)} \tag{16}$$

which is the scaled dot-product softmax attention equation of a transformer applied across competing candidates[4,5,12]. Equation 16 operates at two distinct levels of granularity. Within a sequence pair $(x, y)$, token positions lack a shared coordinate index: the fifth token of one answer does not play the same functional role as the fifth token of a paraphrase or refactored program. Token-level cross-attention evaluates scaled dot products across all pairs of query tokens in $x$ and key tokens in $y$ without requiring pre-aligned positions, forming partner-conditioned representations $z_{x|y}$ and $z_{y|x}$ at computational cost $O(N_x N_y)$ per pair. Conversely, coarse-graining each sequence independently into a pooled unit vector $q_x, k_{yj} \in \mathbb{R}^d$ evaluates Eq. 16 across $N$ queries and $M$ candidates in $O(N + M)$ encoder passes followed by a single matrix product[25,26], while bounding $q_x \cdot k_{yj} \in [-1, 1]$ so that the scale parameter $\tau$ is uniquely identified. Because inner products of $d$-dimensional vectors span interaction matrices of rank at most $d$, whether pooled dual-tower representations suffice or token-level cross-attention is required is an empirical property of the singular-value decay and top-rank structure of the domain's interaction table[72].

Molecular and semantic domains also parallel each other in how contact bilinearity arises[5]. For nucleic acid duplexes and DNA regulatory motifs, bilinearity is given directly in sequence coordinates: nearest-neighbor base-pair stacking energies and position weight matrices sum position by position along the strand[71,73]. For protein recognition, where residues distant along the linear chain fold into three-dimensional contact patches, and for semantic specificity, where logical validity and program behavior depend on compositional structure rather than surface word position, bilinearity is emergent: neural encoders map raw sequences into an embedding coordinate system in which $\Delta G_{\text{int}}(x, y)$ becomes linear in $q_x$ and $k_y$. Three remaining elements of standard transformer layers are engineering parameterizations rather than thermodynamic identities: dividing dot products by $\sqrt{d_k}$ stabilizes logit variance at random initialization (fixing an unlearned scale $\tau = \sqrt{d_k}$), the number of parallel attention heads is an architectural hyperparameter analogous to parallel binding loops such as antibody CDRs[4], and multiplying attention weights onto value vectors aggregates features across layers rather than computing the selection probability itself.

### 3.4 Semantic macrostates and equivalence basins

In statistical mechanics and immunology, a functional binding state is a macrostate realized by many microscopic configurations. At the molecular scale, a bound antibody-antigen complex fluctuates across a thermal ensemble of atomic conformations whose Boltzmann weights sum into the measured $\Delta G_{\text{bind}}$. At the repertoire scale, an adaptive immune response generates many distinct B-cell clones whose antibodies have different amino-acid sequences yet bind the same antigen epitope; relative to antigen recognition, those distinct antibody clones are microstates occupying a single binding macrostate[5,20]. Meaning exhibits the same many-to-one coarse-graining (Figure 2a). Many distinct strings realize a single correct answer to a question: equivalent paraphrases of a scientific mechanism, alternative valid derivations of a mathematical theorem, or distinct computer programs with different variable names or control flow that pass every test of a specification. Applying single-string normalization (Eq. 10) directly when multiple equivalent correct strings appear in the pool divides selection probability among them and penalizes a model for ranking one valid realization above another.

Coarse-graining a set of functionally equivalent strings $M$ into a semantic macrostate, or basin, sums their Boltzmann weights to define the macrostate free energy:

$$\Delta G_M(x) = -\tau \ln \sum_{y \in M} \exp(-\Delta G_{\text{sem}}(x, y) / \tau) \tag{17}$$

As $\tau \to 0$, $\Delta G_M(x)$ approaches the free energy of the single lowest-energy string in $M$. At finite $\tau > 0$, a basin containing $W$ realizations of equal free energy $\Delta G_0$ has macrostate free energy $\Delta G_M(x) = \Delta G_0 - \tau \ln W$, lying below any individual member by the entropic contribution $\tau \ln W$, which is the $TS$ term from Boltzmann's $S = k_{\text{B}} \ln W$ ($\tau \ln W = k_{\text{B}} T \ln W$ when $\tau = k_{\text{B}} T$), evaluated over equivalent realizations of one answer. Writing $p_y = \exp(-\Delta G_{\text{sem}}(x, y) / \tau) / \sum_{y' \in M} \exp(-\Delta G_{\text{sem}}(x, y') / \tau)$ for the normalized Boltzmann weight of realization $y$ within $M$, the effective number of active realizations in the basin is the exponential of its internal Shannon entropy:

$$\Omega_{\text{eff}}(M \mid x) = \exp\left(-\sum_{y \in M} p_y \ln p_y\right) \tag{18}$$

Because the exponential of a Shannon entropy is a perplexity, $\Omega_{\text{eff}}$ is the within-basin perplexity over equivalent realizations, ranging from $\Omega_{\text{eff}} = 1$ when one canonical realization dominates the basin to $\Omega_{\text{eff}} = |M|$ when all members contribute equally. Substituting Eq. 18 into Eq. 17 gives $\Delta G_M(x) = \langle \Delta G_{\text{sem}} \rangle_M - \tau \ln \Omega_{\text{eff}}(M \mid x)$, where $\langle \Delta G_{\text{sem}} \rangle_M = \sum_{y \in M} p_y \, \Delta G_{\text{sem}}(x, y)$, showing that realization diversity lowers macrostate free energy below the mean microstate energy by $\tau \ln \Omega_{\text{eff}}$ (Figure 2a).

Let $M^+(x)$ denote the macrostate of all correct candidate strings in a pool $P_{\text{pool}}(x)$, as certified by an external verifier outside the model, and let $\{M\}$ be any partition of $P_{\text{pool}}(x)$ into disjoint macrostates. By Eq. 17, $\exp(-\Delta G_M(x) / \tau) = \sum_{y \in M} \exp(-\Delta G_{\text{sem}}(x, y) / \tau)$, so summing Boltzmann weights across macrostates in the denominator is algebraically identical to summing across all individual candidate strings in the pool:

$$P(M^+(x) \mid x) = \frac{\exp(-\Delta G_{M^+}(x) / \tau)}{\sum_M \exp(-\Delta G_M(x) / \tau)} = \frac{\sum_{y \in M^+(x)} \exp(-\Delta G_{\text{sem}}(x,y) / \tau)}{\sum_{y' \in P_{\text{pool}}(x)} \exp(-\Delta G_{\text{sem}}(x,y') / \tau)} \tag{19}$$

Equation 19 establishes two practical properties of macrostate selection. First, all verified correct realizations $y \in M^+(x)$ sum cooperatively in the numerator as a single basin rather than competing against one another, and Eq. 19 reduces identically to single-string selection (Eq. 10) whenever $|M^+(x)| = 1$. Whereas semantic entropy clusters generated strings after sampling as an uncertainty diagnostic[31], Eq. 19 incorporates equivalence basins directly into the equilibrium selection probability. Second, because the partition function $Z(x)$ in the denominator is invariant to how incorrect candidates $y' \notin M^+(x)$ are grouped, non-binding candidates require no clustering into sub-macrostates: evaluating and training Eq. 19 requires only a binary external verifier that determines membership in $M^+(x)$. Which domains supply such a verifier and how Eqs. 9 to 19 prescribe the architecture of a TLM are derived next in Section 4.

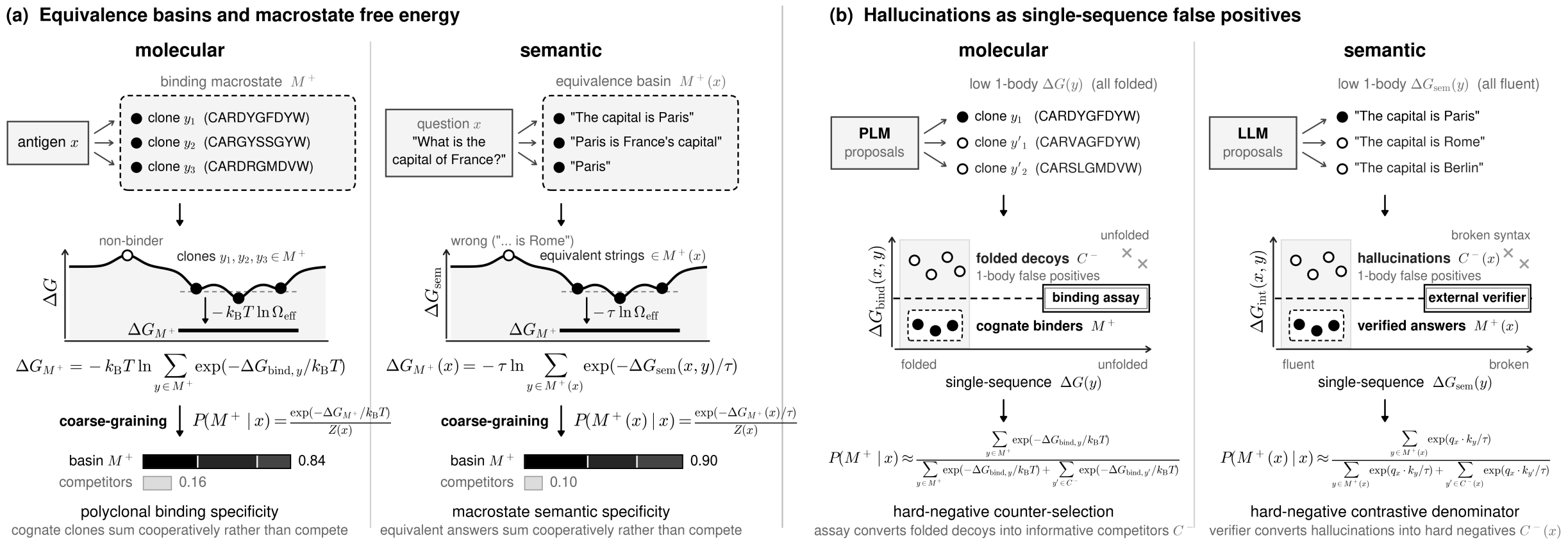

**Figure 2 | Equivalence basins, macrostate free energy, and hallucinations as single-sequence false positives.** **(a)** Distinct cognate antibody clonotypes engaging the same epitope on antigen $x$ (illustrated by distinct 10-residue CDRH3 sequences) and equivalent valid strings answering question $x$ occupy a shared positive macrostate basin $M^+$ or $M^+(x)$. Summing Boltzmann weights across active realizations lowers the macrostate free energy $\Delta G_{M^+}$ below the Boltzmann-weighted mean microstate free energy by the entropic stabilization term $-k_{\text{B}}T \ln \Omega_{\text{eff}}$ or $-\tau \ln \Omega_{\text{eff}}$ (Eqs. 17 and 18), so equivalent realizations sum cooperatively rather than competing against one another under coarse-graining (Eq. 19). **(b)** Pretrained one-body proposal generators (PLMs and LLMs) concentrate samples in low single-sequence free-energy regions (folded chains and fluent strings), where cognate binders and verified answers ($M^+$, filled circles) overlap on the one-body axis with folded non-binding decoys and fluent LLM hallucinations ($C^-$, open circles) while unfolded chains and broken syntax occupy high one-body energy. Screening proposals with a binding assay or external verifier partitions true matches ($\Delta G_{\text{bind}} < 0$ or $\Delta G_{\text{int}} < 0$) from one-body false positives, converting hallucinations directly into informative hard negatives in the sampled competitive denominator (Eq. 20).

# 4 Deriving the Thermodynamic Language Model

## 4.1 Ground-truth domains and stationary semantic landscapes

Inverting probabilities into free-energy differences via Eq. 2 is an algebraic operation that returns finite numbers for any probability distribution over any candidate set. Those numbers carry thermodynamic meaning for selection only when two domain conditions hold. In physical binding (Eq. 9), equilibrium selection rests on a stationary energy landscape, meaning that the free energy of each state is an invariant property of the pair rather than a transient of when it is observed, and on a defined competitor pool physically present in solution. Carrying thermodynamic selection to language requires the semantic counterparts of both conditions: first, a stationary semantic landscape anchored by ground truth, such that whether a candidate $y$ satisfies a question $x$ is fixed and checkable by an external verifier independently of who asks or when; second, a pool of plausible competing candidates that can be enumerated or generated so that the partition function in Eq. 10 is defined.

In solution, competing molecules are physically present; in language, a question does not arrive with its competing answers attached, so a proposal generator such as an autoregressive LLM (Section 2.4) must produce them. Because the set of all possible strings is unbounded, competitive selection normalizes over a finite sampled set $C^-(x)$ of competing candidates:

$$P(y \mid x) \approx \frac{\exp(-\Delta G_{\text{sem}}(x,y) / \tau)}{\exp(-\Delta G_{\text{sem}}(x,y) / \tau) + \sum_{y' \in C^-(x)} \exp(-\Delta G_{\text{sem}}(x,y') / \tau)} \tag{20}$$

which is the sampled normalization underlying noise-contrastive estimation and InfoNCE[23,24]. A sampled pool of size $|C^-(x)|$ bounds[74] the mutual information that single-positive normalization can resolve at $\ln(|C^-(x)| + 1)$, and requires both certified presence of at least one correct response in the pool and informative failing competitors whose weights do not vanish in the denominator. Sampling an LLM for question $x$ can naturally generate such competitors in the form of hallucinations: fluent, syntactically well-formed strings that occupy low single-sequence free energy (high generator probability) yet fail external verification ($y' \notin M^+(x)$). In computational thermodynamics, an LLM hallucination is a high-probability false positive of the single-sequence landscape (Figure 2b). Because an LLM is pretrained by maximum likelihood on observed sequences alone (Eqs. 6 and 8), its objective has no negative-selection term to penalize plausible false outputs, whereas screening an LLM's proposals with an external verifier converts its hallucinations directly into informative hard negatives in $C^-(x)$.

Together, stationary ground truth and generatable competition define a domain test rather than an ad hoc list. Code, mathematics, and the quantitative parts of physics, chemistry, biology, and the engineering sciences satisfy both conditions: a program compiles and passes its specification tests or fails them, a formal proof checks or fails, a quantitative prediction replicates or fails, and an LLM or mutational operator can generate competing candidates for each problem. Open-ended dialogue, creative writing, and matters of subjective preference or style do not satisfy the condition of a stationary semantic landscape; fitting Eq. 3 or Eq. 20 to preference ratings in those settings estimates the distribution of opinions among raters rather than correctness (Section 6). Mixed domains such as clinical or legal reasoning satisfy both conditions on questions governed by established diagnostic or statutory criteria and fail them where verdicts remain interpretive. Molecular recognition is bounded by the same two conditions: kinetically trapped complexes violate stationarity by occupying states other than the free-energy minimum, and multivalent avidity violates independent candidate competition by coupling multiple binding contacts simultaneously.

## 4.2 Semantic specificity as an operational definition of intelligence

Wherever both conditions of Section 4.1 hold, an external verifier determines whether each candidate belongs to $M^+(x)$, and the rate at which a system selects a verified correct response out of a defined pool of competing candidates is well defined and measurable. That selection rate is the semantic specificity of the system in the domain. Like molecular specificity, semantic specificity is a relational property of the selector, the query, and the competitor pool together rather than an intrinsic property of one isolated string: informative hard-negative pools $C^-(x)$ are required to resolve discrimination (Section 4.1), and two systems are compared on identical pools sharing the same reference free energy $F$ (Section 2.1). We propose semantic specificity as an operational definition of intelligence, human or artificial.

Defining intelligence operationally as semantic specificity decouples evaluation from internal mechanism and from a system's self-report. A mathematician or programmer who selects a valid derivation or working program from plausible alternatives and a neural model that selects it perform the identical operation, competitive selection over a candidate pool, and are evaluated by the same external verifier on the same pool; they differ only in how their underlying energy landscapes were acquired, through biological experience and study in one case and parameter estimation in the other. Synthesizing a response de novo (by a human or generative decoder, Eq. 23) is sequential selection over compositional token space and is evaluated under the same definition by entering generated candidates into a shared verifier-judged pool. Because every physical assay, formal checker, or human evaluator has a measurable or bounded error rate, the verifier's own accuracy sets the upper ceiling on what any measurement of semantic specificity can certify (Section 5.3). Outside ground-truth domains where no external verifier exists, semantic specificity is undefined and this operational definition makes no claim.

## 4.3 The contrastive encoder and generative decoder architecture

Equations 9 to 23 prescribe the complete neural architecture of a Thermodynamic Language Model (TLM) step by step, matching the derivation of a Specificity Foundation Model (SFM) for molecular recognition[5,6]. Because Eq. 12 separates single-sequence plausibility from pairwise interaction, pretrained LLMs encode the query $x$ and each candidate $y$ separately and remain frozen, spending trainable parameters exclusively on estimating the interaction rather than relearning language syntax. Above the frozen backbones, a trainable contrastive encoder computes pairwise compatibility scores $s_\theta(x, y) = -\Delta G_{int,\theta}(x, y)$ by scaled dot-product attention (Eqs. 15 and 16): either dual projection towers mapping frozen representations to unit-normalized vectors $q_x, k_y \in \mathbb{R}^d$ scored by cosine similarity $q_x \cdot k_y$ when the interaction is low-rank, or token-level cross-attention layers followed by unit-normalized projection when token-pair coupling requires both strings simultaneously (Section 3.3). Bounding $s_\theta(x, y) \in [-1, 1]$ prevents projection norms from rescaling the logits, uniquely identifying the learned temperature $\tau > 0$.

Training the contrastive encoder to maximize the log-likelihood of selecting the verified macrostate $M^+(x)$ (Eq. 19) over a sampled set $C^-(x)$ of verified failing competitors yields the macrostate InfoNCE objective:

$$\mathcal{L}_{x \to y} = -\ln \frac{\sum_{y \in M^+(x)} \exp(s_\theta(x,y) / \tau)}{\sum_{y \in M^+(x)} \exp(s_\theta(x,y) / \tau) + \sum_{y' \in C^-(x)} \exp(s_\theta(x,y') / \tau)} \tag{21}$$

With failing competitors drawn from a distribution $\rho(y \mid x)$, the Bayes-optimal score of InfoNCE[24,74,75] satisfies $s^*(x, y) / \tau = \ln[P(y \mid x) / \rho(y \mid x)] + c(x)$, where $c(x)$ cancels across candidates sharing $x$. The competitor pool $C^-(x)$ therefore fixes what the contrastive encoder learns: combining in-batch candidates from other questions ($\rho(y \mid x) = P(y)$, masking any known cross-satisfying pairs, which recovers $-\Delta G_{\text{int}}(x, y)$ of Eq. 13 across questions) with verified failing candidates proposed for the same question $x$ trains the encoder directly against LLM hallucinations as hard negatives[76]. Because the gradient of Eq. 21 with respect to a negative candidate $y'$ is proportional to its Boltzmann selection weight $P_\theta(y' \mid x)$, easy unrelated negatives contribute near-zero gradient, whereas high-probability hallucinations dominate the gradient and force the encoder to separate true semantic specificity from surface fluency. Adaptive immunity uses a parallel hard-negative training mechanism during T cell maturation in the thymus: the autoimmune regulator protein (AIRE) exposes developing T cells to self-proteins normally expressed only in peripheral organs, eliminating T cells whose receptors strongly bind these self-antigens before they can enter circulation and cause autoimmunity[4,77]. Because pairwise interaction free energy is symmetric ($\Delta G_{\text{int}}(x, y) = \Delta G_{\text{int}}(y, x)$) while $\mathcal{L}_{x \to y}$ alone leaves the per-query offset $c(x)$ unconstrained across questions, pairing forward competition ($\mathcal{L}_{x \to y}$) with reverse competition across distinct in-batch questions ($\mathcal{L}_{y \to x}$) calibrates cross-query scores and motivates the symmetric contrastive loss[5,25]:

$$\mathcal{L}_{\text{TLM}} = \frac{1}{2} \left( \mathcal{L}_{x \to y} + \mathcal{L}_{y \to x} \right) \tag{22}$$

Whereas the contrastive encoder ranks candidate pools in both directions, synthesizing novel candidates directly toward the verified basin $M^+(x)$ adds a cross-attentive generative decoder[5,6] conditioned on the unpooled token representations $H_x$ of query $x$. At every decoding layer, candidate token states form queries that attend to keys and values projected from $H_x$ via scaled dot-product cross-attention, implementing Boltzmann contact weighting (Eq. 16) between generated positions and target features. Under an autoregressive parameterization[78], the generative decoder models the conditional probability of verified basin members $y \in M^+(x)$:

$$P_\varphi(y \mid x) = \prod_{t=1}^{L+1} P_\varphi(y_t \mid y_{<t}, H_x) \tag{23}$$

trained from random initialization (or lightweight adapters) exclusively on verified positive pairs $(x, y)$ with $y \in M^+(x)$, spending decoder training compute strictly on verified solutions; discrete diffusion decoders share the identical cross-attention conditioning interface on $H_x$ while unmasking positions in parallel rather than sequentially[79,80]. Table 1 classifies every component of the resulting TLM architecture as derived from computational thermodynamics (Eqs. 9 to 23), fixed by empirical measurement on the target domain, or left as an engineering parameterization tested by ablation (Figure 3a).

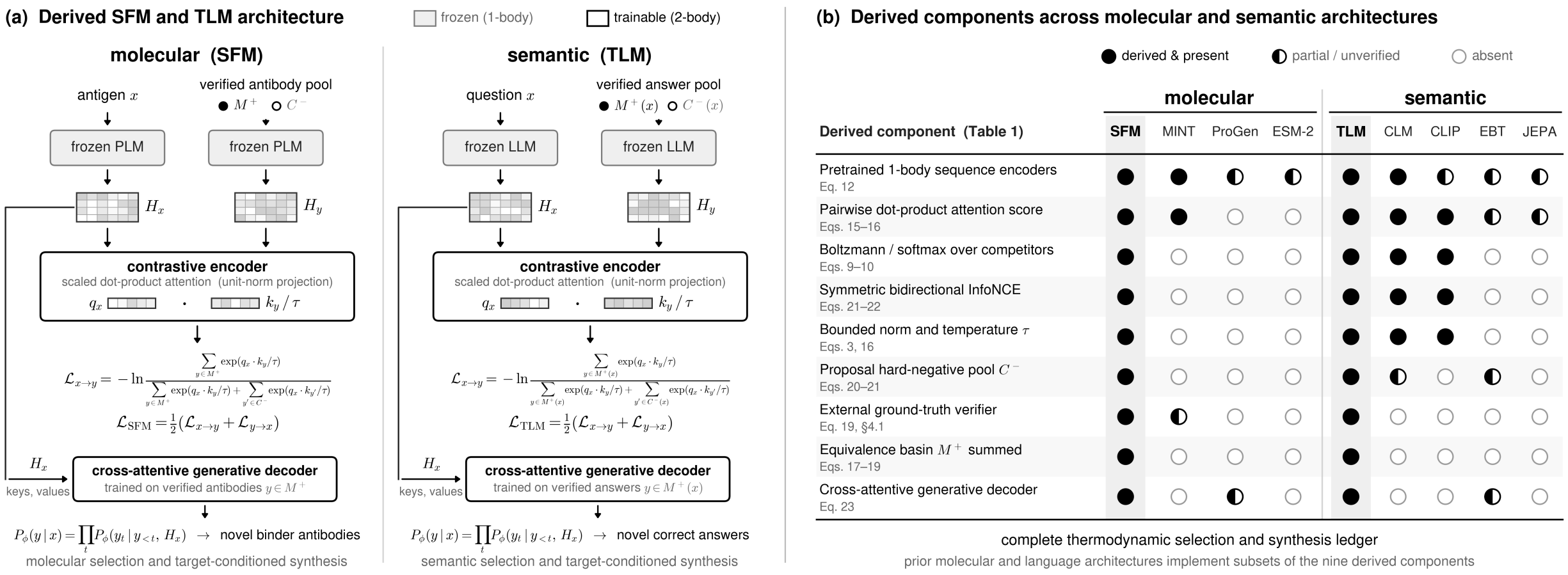

**(b) Derived components across molecular and semantic architectures**

● derived & present  ◐ partial / unverified  ○ absent

| | molecular | | | | semantic | | | | |
|---|---|---|---|---|---|---|---|---|---|
| **Derived component (Table 1)** | **SFM** | MINT | ProGen | ESM-2 | **TLM** | CLM | CLIP | EBT | JEPA |
| Pretrained 1-body sequence encoders<br>Eq. 12 | ● | ● | ◐ | ◐ | ● | ● | ◐ | ◐ | ◐ |
| Pairwise dot-product attention score<br>Eqs. 15–16 | ● | ● | ○ | ○ | ● | ● | ● | ◐ | ◐ |
| Boltzmann / softmax over competitors<br>Eqs. 9–10 | ● | ○ | ○ | ○ | ● | ● | ● | ○ | ○ |
| Symmetric bidirectional InfoNCE<br>Eqs. 21–22 | ● | ○ | ○ | ○ | ● | ● | ● | ○ | ○ |
| Bounded norm and temperature $\tau$<br>Eqs. 3, 16 | ● | ○ | ○ | ○ | ● | ● | ● | ○ | ○ |
| Proposal hard-negative pool $C^-$<br>Eqs. 20–21 | ● | ○ | ○ | ○ | ● | ◐ | ○ | ◐ | ○ |
| External ground-truth verifier<br>Eq. 19, §4.1 | ● | ◐ | ○ | ○ | ● | ○ | ○ | ○ | ○ |
| Equivalence basin $M^+$ summed<br>Eqs. 17–19 | ● | ○ | ○ | ○ | ● | ○ | ○ | ○ | ○ |
| Cross-attentive generative decoder<br>Eq. 23 | ● | ○ | ◐ | ○ | ● | ○ | ○ | ◐ | ○ |

complete thermodynamic selection and synthesis ledger
prior molecular and language architectures implement subsets of the nine derived components

**Figure 3 | Derived architecture of Specificity Foundation Models (SFMs) and Thermodynamic Language Models (TLMs) and component comparison across prior architectures. (a)** Side-by-side SFM and TLM architecture: frozen pretrained one-body sequence models (PLMs or LLMs) encode the target ($x$: antigen or question) and externally verified pools (verified antibody pool or verified answer pool partitioned into $M^+$ and $C^-$) into unpooled token representations $H_x$ and $H_y$; a trainable contrastive encoder computes pairwise interaction scores via scaled dot-product attention over unit-normalized projections ($q_x \cdot k_y / \tau$, uniquely identifying $\tau > 0$ under pooled dual-tower cosine or token cross-attention) trained by symmetric macrostate InfoNCE (Eqs. 21 and 22) against verified failing competitors including LLM hallucinations; and a trainable cross-attentive generative decoder conditioned on $H_x$ synthesizes novel binder antibodies or novel correct answers toward $M^+$ (Eq. 23). **(b)** Architectural component ledger comparing molecular models (SFM, MINT, ProGen, and ESM-2) and semantic models (TLM, CLM, CLIP, EBT, and JEPA) across the nine derived requirements of Table 1 (filled circles, derived and present; half-filled circles, partial or unverified implementation; open circles, absent).

**Table 1 | Architectural components of a Thermodynamic Language Model (TLM) and their status.** A component derived from computational thermodynamics follows directly from an equation of Sections 2 to 4; a component fixed by measurement is settled by a defined diagnostic on the target domain; an engineering parameterization carries neither and is evaluated by ablation (Section 7). Deleting each derived component in turn defines the architectural ablation program.

| Component | Status | Thermodynamic basis or test |
|---|---|---|
| Pretrained sequence encoders (one per partner, or shared) | derived | Eq. 12: pairwise free energy separates into single-sequence landscapes plus an interaction |
| Compatibility score via scaled dot-product attention | derived | Eqs. 15 and 16: contact-decomposable interaction energy maps to query-key inner products |
| Normalized exponential (softmax) over competitors | derived | Eqs. 9 and 10: unique selection function satisfying the second law of thermodynamics, Luce's axiom, and translation invariance |
| Positive equivalence basin $M^+(x)$ summed in numerator | derived | Eqs. 17 to 19: distinct strings satisfying the verifier form one semantic macrostate |
| External verifier defining basin membership | derived | Eq. 19 and Section 4.1: stationary ground truth cannot be self-certified by the model |
| Proposal generator and hard-negative pool $C^-(x)$ | derived | Eqs. 20 and 21: text competitors are generated and verified, turning hallucinations into hard negatives |
| Symmetric bidirectional InfoNCE objective | derived | Eqs. 21 and 22: maximum-likelihood estimation of bidirectional competitive selection |
| Bounded representation norm and temperature $\tau$ | derived | Eqs. 3 and 16: sets the semantic energy unit and is identified only when scores are bounded |
| Cross-attentive generative decoder interface | derived | Eq. 23: target-conditioned synthesis attends to query features via Boltzmann contact weights |
| Pooled dual-tower inner product vs. token cross-attention | fixed by measurement | Section 3.3: singular-value spectrum and top-rank accuracy of the domain interaction matrix |
| Frozen vs. fine-tuned sequence backbones | fixed by measurement | Section 4.3 and Table 4, Rows 9 and 10: verified corpus diversity relative to backbone parameter capacity |
| Competitor pool size $\lvert C^-(x)\rvert$ and batch composition | fixed by measurement | Eq. 20: mutual-information ceiling $\ln(\lvert C^-(x)\rvert + 1)$ and partition-function approximation |
| Learned vs. fixed temperature $\tau$ | fixed by measurement | Section 4.3 and Table 4, Row 8: ablation of learned $\log \tau$ against fixed initialization |
| Decoder parameterization (autoregressive vs. diffusion) | engineering | Eq. 23: sequential vs. parallel token generation sharing the same cross-attention interface |
| Initialization scaling by $\sqrt{d_k}$, head count, value projection | engineering | Section 3.3: variance stabilization and multi-layer aggregation rather than selection physics |
| Extraction layer, token pooling, projection width, network depth, and optimizer schedule | engineering | informed by interaction rank and settled by ablation (Section 7) |

## 4.4 Comparison with prior molecular and language architectures

Computational thermodynamics separates three operations that single-model pipelines conflate and assigns each to a distinct tool (Table 2). An LLM, autoregressive or masked, estimates the single-sequence energy landscape and acts as a proposal generator of plausible candidates. A TLM estimates pairwise interaction energies via its contrastive encoder to select among competing candidates and synthesizes new candidates conditioned on the target representation via its cross-attentive generative decoder. An external verifier, a human or another orthogonal method such as a code compiler, mathematical proof verifier, or experimental assay, determines membership in $M^+(x)$ and anchors the ground-truth landscape.

**Table 2 | Computational thermodynamic tools for semantic modeling and engineering.** Separating proposal generation on single-sequence landscapes, competitive selection and conditional synthesis on pairwise landscapes, and external ground-truth verification.

| Tool | Quantity it estimates or supplies | Trained on | What it requires |
| --- | --- | --- | --- |
| LLM, autoregressive or masked | Single-sequence free energy $\Delta G_{\text{sem}}(x)$ or $\Delta G_{\text{PLL}}(x)$ (Eqs. 6 and 8); acts as a proposal generator of plausible candidates | Unlabelled single sequences | A sequence database or text corpus |
| TLM (contrastive encoder and generative decoder) | Pairwise interaction energy $\Delta G_{\text{int}}(x, y)$, competitive selection probability $P(M^+(x) \mid x)$ (Eqs. 19, 21, 22), and target-conditioned synthesis $P_\varphi(y \mid x)$ (Eq. 23) | Verified positive basins $M^+(x)$ and failing competitors $C^-(x)$ | Generated competitor pools and external verifier verdicts |
| External verifier (a human or another orthogonal method) | Membership of a candidate in the correct macrostate $M^+(x)$, fixing the stationary semantic landscape | Not trained (compiler, proof verifier, assay, or human) or an independent modality | Ground-truth domain conditions (Section 4.1); its error rate bounds certified accuracy |

Prior machine-learning and biomolecular architectures implement subsets of the components in Table 1 from empirical starting points (Figure 3b). Cross-modal contrastive models such as CLIP[25] and contrastive language models (CLM)[26] pair frozen or trainable dual encoders with symmetric InfoNCE and a learned temperature, but treat each observed text pair as a singleton without verified equivalence basins $M^+(x)$ or verifier-certified same-query failing negatives; pre-generated hard negatives in CLM alter the proposal distribution $\rho$ without certifying whether a negative is genuinely incorrect or an alternative valid solution. Energy-based models, residual energy rerankers, and energy-based transformers (EBT) assign scalar energies to joint input-candidate pairs[27–29,81] without normalizing selection probabilities across an explicit competitor pool, whereas joint-embedding predictive architectures (JEPA)[30] predict target embeddings without contrastive competitor normalization and semantic entropy[31] clusters equivalent generations only as a post-hoc diagnostic. In biomolecular modeling, the ESM-2 model[17] and ProGen[18] fit single-sequence landscapes without partner interaction, and MINT[82] adds cross-chain attention without competitive InfoNCE normalization across non-cognate partners, whereas full SFMs combine the contrastive encoder, symmetric InfoNCE, learned temperature, and cross-attentive generative decoder across molecular recognition domains[5,6,20]. Whether uniting the full set of derived components in Table 1 alters the functional form of performance scaling with training diversity, such as shifting power-law scaling[26,83] toward saturating parameter estimation[5], or changes its constants and exponents is an open empirical question specified for measurement in Section 7.

# 5 Semantic engineering

## 5.1 Directed evolution as laboratory thermodynamic selection

Evolution selects functional biomolecules across generations; molecular engineering makes thermodynamic selection controllable in the laboratory through directed evolution, constructing libraries of mutated sequence variants and screening them with an experimental binding assay acting as the external verifier[32–34] (Figure 4a). Coupled to deep sequencing, deep mutational scanning (DMS) replaces each position $i$ of a reference binder $y_{\text{ref}}$ with alternative residues $v$, separates binding from non-binding populations by experimental selection (e.g., cell surface display), and converts the enrichment ratio of variant frequencies in the selected population ($f_{\text{sel}}$) relative to the input reference library ($f_{\text{ref}}$), normalized to the unmutated reference binder $y_{\text{ref}}$, into a single-site binding free-energy change[84]:

$$\Delta\Delta G(i \rightarrow v) \approx -k_{\text{B}}T \ln \frac{f_{\text{sel}}(v) / f_{\text{ref}}(v)}{f_{\text{sel}}(y_{\text{ref}}) / f_{\text{ref}}(y_{\text{ref}})} \tag{24}$$

Because every variant passes through the same experimental selection alongside the parent sequence, all shared reference offsets cancel in Eq. 24. Across all sites of the parent molecule, the scan yields a positional tolerance map distinguishing conserved essential positions that abolish binding when mutated, mutable interface positions that tolerate a subset of substitutions, and neutral positions that accept nearly all substitutions[85,86] (Figure 4b).

A single-site scan is first-order: epistatic couplings $\varepsilon_{ab}$ (Eq. 14) cause multi-site combinations to depart from sums of single-site effects, while combinatorial sequence space grows exponentially beyond physical screening limits. Varying twenty interface residues of a protein spans $20^{20} \approx 10^{26}$ sequences, compared with the limits of physical screening up to $10^9$ to $10^{11}$ variants in yeast or phage display[87]. Deep mutational learning (DML) overcomes this physical bottleneck by using DMS tolerance maps to design combinatorial mutagenesis libraries onto mutable interface positions, sorting a tractable sample into verified binders and non-binders to generate labeled training data, and training sequence-to-specificity models on both classes to screen millions to billions of unassayed variants in silico[35,36,88] (Figure 4a,b).

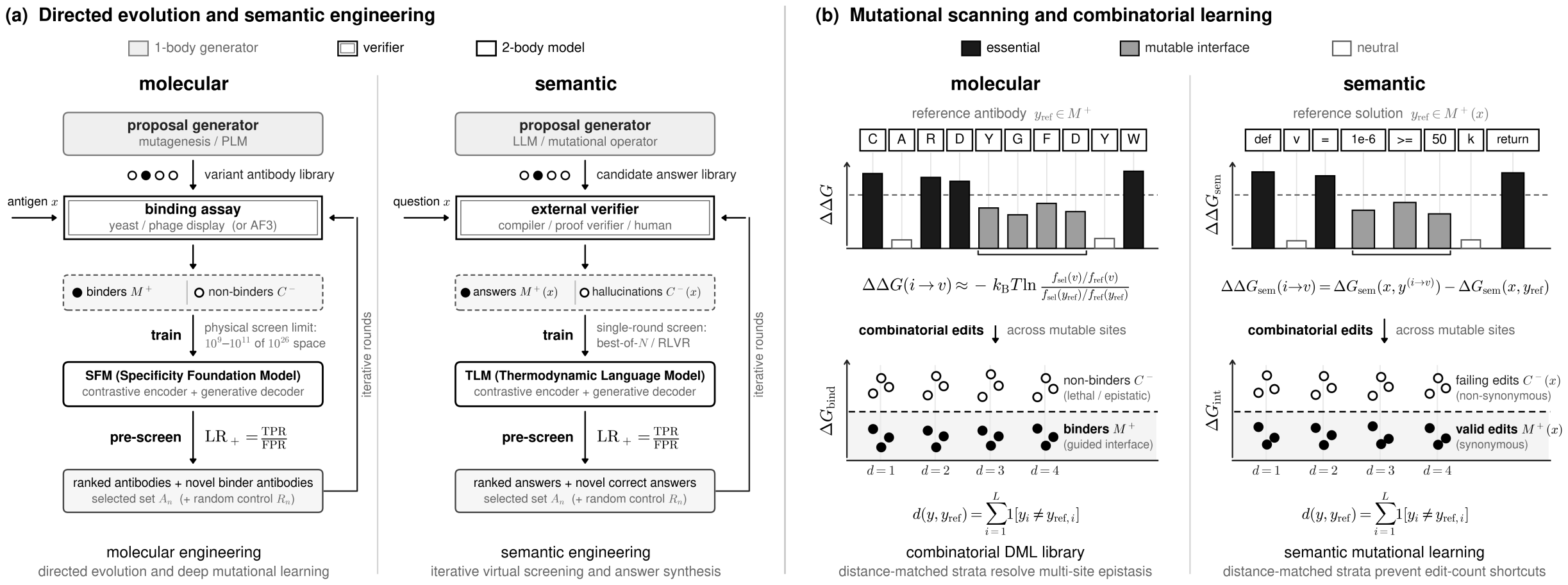

**Figure 4 | Directed evolution, semantic engineering, and mutational learning across molecular and semantic systems.** **(a)** Side-by-side workflow of molecular engineering and semantic engineering: a one-body proposal generator (mutagenesis or PLM for antibodies; LLM or mutational operator for candidate answers) produces a candidate library; an external ground-truth verifier (experimental binding assay or orthogonal structural co-folding such as AlphaFold-3 (AF3) against antigen $x$; code compiler, mathematical proof verifier, or human against question $x$) partitions proposals into verified positives ($M^+$ or $M^+(x)$, filled circles) and failing competitors ($C^-$ or hallucinations $C^-(x)$, open circles), marking where physical display limits ($10^9$ to $10^{11}$ of $10^{26}$ sequences) and single-round test-time LLM verification (best-of-$N$ and RLVR) stop; and a trainable two-body specificity model (SFM or TLM) trained on both classes pre-screens unverified pools with positive likelihood ratio $\mathrm{LR}_+ = \mathrm{TPR} / \mathrm{FPR}$ (Eq. 27) and synthesizes novel binder antibodies or novel correct answers (selected set $A_n$ alongside reserved random control $R_n$, Eq. 29) across iterative rounds. **(b)** Single-site mutational scanning and combinatorial mutational learning: exhaustive single-position perturbations around a verified reference antibody or reference solution $y_{\mathrm{ref}} \in M^+$ map free-energy changes $\Delta\Delta G$ (Eq. 24) and $\Delta\Delta G_{\mathrm{sem}}$ (Eq. 25), partitioning positions into essential (black), mutable interface (grey), and neutral (white) sites; combinatorial edits across mutable interface sites populate both verified positives and failing competitors across every edit-distance stratum $d(y, y_{\mathrm{ref}})$ (Eq. 26), resolving multi-site epistasis in DML while preventing edit-count shortcut learning in semantic mutational learning.

## 5.2 Proposal generators, selectors, and verifiers in semantic engineering

Semantic engineering carries the workflow of directed evolution and DML directly to formal and scientific problems through the three tools of Table 2 (Figure 4a). First, a proposal generator, such as an LLM sampling its single-sequence landscape, a targeted mutational operator, or a human specialist, produces a library of candidate responses for each problem $x$. Second, an external verifier, such as a code compiler, a mathematical proof verifier, an experimental measurement, or a human evaluator, screens the library to partition candidates into the verified positive basin $M^+(x)$ and verified failing competitors $C^-(x)$. Third, a TLM trained on those verified outcomes estimates the pairwise interaction landscape $\Delta G_{\mathrm{int}}(x, y)$ to select candidates across unscreened pools via its contrastive encoder and synthesize new candidates toward $M^+(x)$ via its generative decoder.

Seen through computational thermodynamics, contemporary LLM reasoning and test-time compute workflows in mathematics and coding are direct instances of single-round directed-evolution screening in semantic space. Best-of-$N$ sampling with outcome or step verifiers in mathematics[37,40], execution-filtered program synthesis[38,39], and reinforcement learning with verifiable rewards (RLVR)[41,42] couple an LLM proposal generator to an external verifier that screens candidate solutions for correctness. In each case, accuracy beyond single-pass generation comes from adding external verification and selection onto a single-sequence generator rather than from altering the generator's pretraining objective.

Just as physical display limits constrain wet-lab directed evolution, verifier throughput and verifier fidelity constrain brute-force screening in both molecular and semantic engineering. In drug and protein discovery, experimental binding assays such as surface plasmon resonance, chemoproteomics, or display sorting measure physical equilibrium binding directly, but synthesis and assay throughput restrict how many candidate pairs can be screened experimentally. Structure-prediction models operating in three-dimensional coordinate space, notably AlphaFold 3 (AF3)[89] and the Boltz-class models[90], expand screening capacity by serving as orthogonal computational verifiers for sequence-native models such as the drug-target Specificity Foundation Model (dtSFM)[5,6]. Even so, co-folding every candidate complex requires minutes of GPU compute per pair, orders of magnitude slower than SFM scoring, and replaces a direct physical measurement with a learned structural predictor whose own error rate bounds the quality of any training or verification labels it supplies. Semantic engineering faces the identical trade-off: executing comprehensive test suites across sandboxed inputs, checking formal proof trees, running numerical simulations, or consulting human experts becomes prohibitive when candidate pools scale across thousands of proposals per problem, motivating a fast sequence-native TLM selector trained on verified positives and failing competitors to pre-screen pools before spending expensive verifier calls.

### 5.3 Orthogonal verification versus same-model distillation

No verifier is an infallible oracle. Every physical assay, computational classifier, formal checker, or human evaluator carries a non-zero error rate on the candidates it screens, and a model trained on verifier verdicts inherits those errors alongside true labels, making the verifier's error rate the hard upper ceiling on certified specificity. Comparing physical binding assays with AF3 in dtSFM illustrates both the power of orthogonal verification and this error ceiling[5,6] (Figure 5a). In dtSFM, candidate molecules are ranked and generated strictly from SMILES and amino-acid sequences without three-dimensional coordinates, whereas AF3 evaluates complexes by diffusion directly on three-dimensional atom coordinates[89]. Because the two systems share no architecture, training objective, or representational basis, their prediction errors are empirically uncorrelated across generated candidates (Pearson $r \approx 0$ between dtSFM cosine scores and AF3 interface confidence[6]), so structural confirmation by AF3 provides independent corroboration rather than shared representational bias. At the same time, unlike a wet-lab binding assay, AF3 has systematic structural blind spots: interface confidence metrics fail to correlate monotonically with measured binding affinity on designed protein binders[91], and permissive structural gates pass a substantial fraction of non-binding decoys[6]. Whenever a computational structural model such as AF3 or Boltz-class model supplies verification gates or synthetic complex structures in place of direct experimental measurements[6,92], its false-positive and false-negative rates bound the specificity that the downstream model can learn until wet-lab experiments arbitrate. Semantic verifiers obey the same ceiling: a code verifier whose test suite under-specifies boundary cases admits incorrect programs as false-pass positives, bounding the TLM by the strength of the suite.

Verification changes in kind when an LLM from the same model class is prompted to act as the judge of candidate answers (Figure 5a). Unlike AF3 relative to dtSFM, or a code compiler and proof verifier relative to an LLM, an LLM judge shares token representations, pretraining data, and single-sequence priors with both the LLM proposal generator and the frozen LLM encoders of the TLM. Fluent hallucinations that occupy low single-sequence free energy under the generator are systematically more likely to receive high scores from a same-class LLM judge, correlating generator, selector, and judge errors rather than decorrelating them. Supervising a TLM with verdicts from an LLM judge is therefore teacher-student distillation rather than ground-truth verification. Such distillation remains practically valuable in domains where frontier LLM judges are accurate: a dual-tower TLM replaces $M$ expensive joint $O(N_x N_y)$ judge calls with $O(N + M)$ vector encodings or pre-screens large candidate pools so the frontier judge evaluates only the top-ranked subset, while its accuracy remains bounded by the teacher's correlated blind spots.

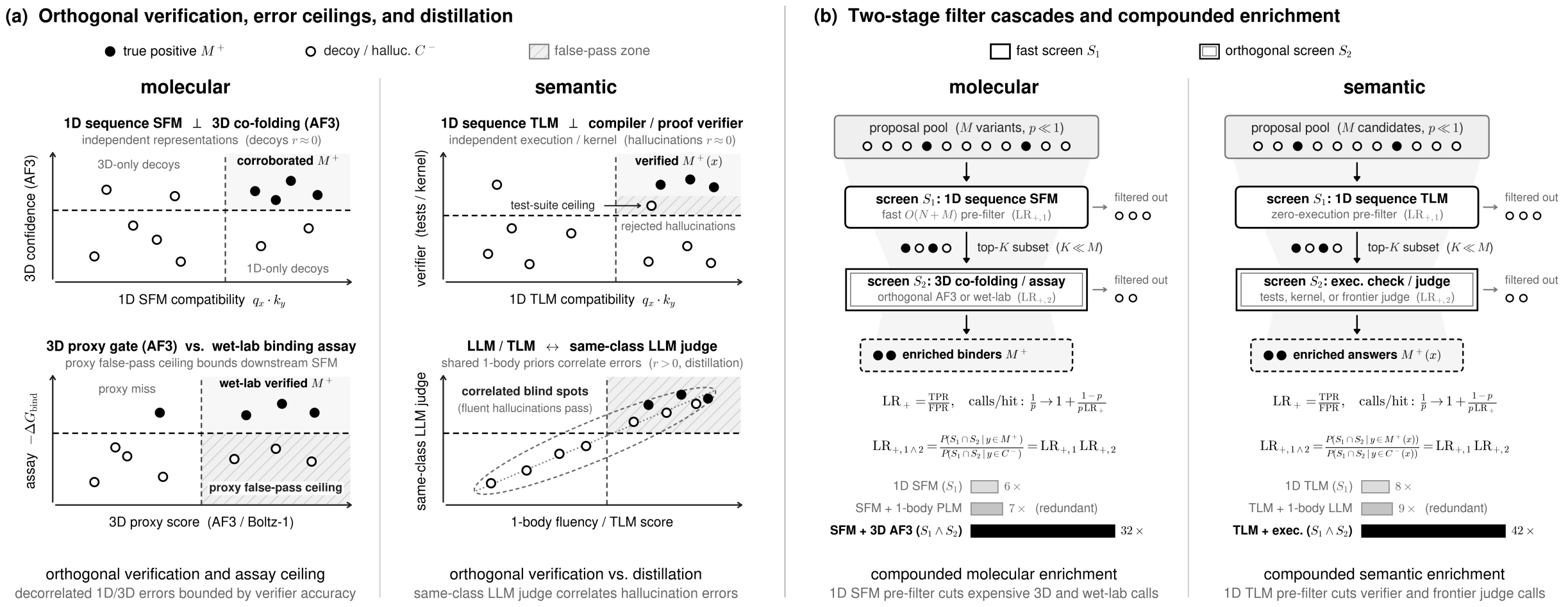

**Figure 5 | Orthogonal verification, error ceilings, distillation, and two-stage filter cascades across molecular and semantic systems. (a)** Two-dimensional score and verification planes comparing orthogonal verification against proxy error ceilings and correlated distillation (filled circles, verified positives $M^+$ or $M^+(x)$; open circles, non-binding decoys $C^-$ or hallucinations $C^-(x)$; hatched regions, false-pass zones). In molecular recognition (left), sequence-native 1D SFM compatibility ($q_x \cdot k_y$) and 3D structural co-folding (AF3) share no representational basis, decorrelating decoy errors ($r \approx 0$) to isolate corroborated binders $M^+$ (top), whereas supervising against a permissive 3D proxy gate (AF3) in place of a wet-lab binding assay ($-\Delta G_{\text{bind}}$) admits proxy false-pass decoys and misses false-negative binders up to the proxy ceiling (bottom). In semantic modeling (right), pairing a 1D sequence TLM with an orthogonal code compiler or proof verifier decorrelates hallucination errors ($r \approx 0$) up to the test-suite ceiling (top), whereas prompting a same-class LLM judge shares one-body fluency priors ($r > 0$), admitting fluent hallucinations into the correlated false-pass zone and reducing supervision to teacher-student distillation (bottom). **(b)** Two-stage filter cascades screening a proposal pool of size $M$ at low base prevalence $p \ll 1$: a fast primary screen $S_1$ (1D SFM in $O(N + M)$ or zero-execution 1D TLM, likelihood ratio $\text{LR}_{+,1}$) filters out bulk decoys and hallucinations so only the top-$K$ subset ($K \ll M$) enters an expensive orthogonal secondary screen $S_2$ (3D co-folding or physical assay; execution checks, proof kernel, or frontier judge, $\text{LR}_{+,2}$), reducing expected expensive calls per hit from $1 / p$ to $1 + (1 - p) / (p\ \text{LR}_+)$ (Eq. 27) and compounding joint enrichment $\text{LR}_{+,1\wedge 2} = \text{LR}_{+,1}\ \text{LR}_{+,2}$ under class-conditional independence (Eq. 28), unlike redundant one-body PLM or LLM rescoring.

## 5.4 Semantic mutational learning, filter cascades, and generative synthesis

Semantic mutational learning maps local tolerance and combinatorial specificity around verified answers using the exact two-stage design of DMS and DML (Section 5.1). Starting from a verified reference solution $y_{\text{ref}} \in M^+(x)$, single-token substitutions or typed semantic edits (such as flipping a relational operator, shifting a constant, or renaming a local variable) generate perturbed candidates $y^{(i \to v)}$ whose pairwise free-energy change relative to $x$ is

$$\Delta\Delta G_{\text{sem}}(i \to v) = \Delta G_{\text{sem}}\left(x, y^{(i \to v)}\right) - \Delta G_{\text{sem}}(x, y_{\text{ref}}) \tag{25}$$

in which the query partition offset $F(x)$ cancels identically. Screening every single-position substitution with the external verifier classifies positions of $y_{\text{ref}}$ into essential sites (no tested substitution remains in $M^+(x)$), mutable interface sites (some substitutions remain in $M^+(x)$ while others fail), and neutral sites (all tested substitutions remain in $M^+(x)$). Combinatorial libraries then introduce multiple substitutions simultaneously across mutable interface sites at edit distance

$$d(y, y_{\text{ref}}) = \sum_{i=1}^{L} \mathbf{1}\left[y_i \neq y_{\text{ref},i}\right] \tag{26}$$

If surviving members of $M^+(x)$ concentrate at small $d$ while failing variants concentrate at large $d$, a model can minimize contrastive or classification loss simply by counting edits from $y_{\text{ref}}$ rather than learning semantic specificity, an instance of shortcut learning[93] observed directly when models trained on single-site DMS data alone failed on multi-site SARS-CoV-2 RBD variants[36]. Ensuring that both verified positives (via DMS-guided interface combinations) and verified negatives (via random or lethal-spiked combinations) populate every edit-distance stratum $d$, and evaluating against edit-site metadata baselines, forces the TLM to separate basin-preserving (synonymous) from basin-breaking (non-synonymous) perturbations (Figure 4b). When an external verifier evaluates a suite of individual constraints (such as individual test cases or proof obligations, analogous to distinct epitopes on an antigen), candidates resolve into full basin members, partial binders, and non-binders, enabling a companion per-constraint two-body head to localize which specific constraint a perturbation breaks.

At deployment, a trained TLM ranks candidate pools ahead of expensive verifiers or secondary filters. Because the base prevalence $p = P(y \in M^+(x))$ of valid answers in a proposal pool varies across problem difficulties, screening enrichment is measured independently of prevalence by the positive likelihood ratio:

$$LR_+ = \frac{\text{TPR}}{\text{FPR}} \tag{27}$$

where $\text{TPR} = P(\text{screen+} \mid y \in M^+(x))$ and $\text{FPR} = P(\text{screen+} \mid y \notin M^+(x))$, reducing expected verifier calls per discovered solution from $1 / p$ under random order to $1 + (1 - p) / (p \text{ LR}_+$; Figure 5b). When two primary screens $S_1$ and $S_2$ are combined, such as pairing a zero-execution TLM score with output agreement across test inputs, a small public example filter, or a frontier LLM judge, the joint likelihood ratio is

$$LR_{+,1 \wedge 2} = \frac{P\left(S_1 \cap S_2 \mid y \in M^+(x)\right)}{P\left(S_1 \cap S_2 \mid y \notin M^+(x)\right)} \tag{28}$$

which equals the product $\text{LR}_{+,1} \text{ LR}_{+,2}$ under class-conditional independence in both classes. Measuring rank correlation between two screens across verified failing candidates ($y \notin M^+(x)$) diagnoses whether their false positives overlap: combining a two-body TLM with a redundant single-sequence LLM score adds little enrichment, whereas combining a TLM with orthogonal execution checks or cascading a TLM pre-filter ahead of an LLM judge compounds enrichment while cutting judge and verifier calls (Figure 5b).

Closing the semantic engineering loop across multiple rounds alternates candidate generation (by LLM proposals, mutational libraries, or the TLM's cross-attentive decoder of Eq. 23), TLM virtual selection[94,95] of high-scoring and boundary-uncertain candidates $A_n$, external verification, and retraining[5,22] (Figure 4a). Because $A_n$ is chosen by the model of round $n$, each round must also verify a reserved random stratum $R_n$ sampled across edit distances independently of model scores and monitor the generalization difference:

$$\delta_n = \text{acc}(\theta_n; R_n) - \text{acc}(\theta_n; A_n) \tag{29}$$

Rising accuracy on both $A_n$ and $R_n$ confirms that the loop is learning the underlying semantic landscape rather than overfitting its own selection policy. Three fundamental limits nonetheless bound any iterative loop: certified accuracy cannot surpass the verifier's error rate (Section 5.3), sites misclassified as strictly essential in a first-order scan create epistatic blind spots unless probed combinatorially (as observed at Omicron escape positions 486 and 496 of SARS-CoV-2 RBD[36]), and generative synthesis cannot extrapolate to problem classes absent from both the proposal generator and the verified training corpus.

# 6 Safety based on computational thermodynamics

## 6.1 Adaptive immunity: positive selection, negative selection, and tolerance

Biological systems regulate safety through competitive molecular specificity. In adaptive immunity, V(D)J recombination generates vast repertoires of B cell receptors (BCRs) and T cell receptors (TCRs) whose sequences are sampled before pathogen encounter, creating the risk of self-reactivity alongside protective recognition. Developing lymphocytes are therefore shaped by two opposing thermodynamic selection steps: positive selection retains receptors capable of functional antigen engagement, whereas negative selection, including AIRE-mediated presentation of peripheral self-proteins to developing T cells in the thymus, eliminates receptors whose binding free energy for self-antigens is too favorable, establishing central tolerance and preventing autoimmunity[4,43–45,77] (Figure 6a). Even after stringent central deletion, some self-reactive lymphocytes escape into circulation and are restrained by peripheral tolerance mechanisms acting beyond receptor-antigen binding alone, including clonal anergy, co-inhibitory receptor checkpoints, and active suppression by regulatory T cells[96,97] (Figure 6b).

Therapeutic drug safety obeys the same competitive formulation. Whether a small molecule or biologics candidate is safe is not determined by its binding free energy $\Delta G_{\text{bind}}$ for the intended therapeutic target in isolation, which is a single-pair affinity measurement, but by its competitive selectivity across an explicitly enumerated panel of off-target human proteins present in the host[6,46] (Figure 6a). In Eq. 9, off-target proteins enter the partition function $Z$ directly as competing states: if a candidate binds an essential off-target protein with comparable or lower free energy than its intended target, equilibrium occupancy shifts toward toxicity regardless of on-target potency. Any off-target omitted from the counter-screening panel is absent from $Z$ during optimization, and any false negative in the counter-screening assay bounds the safety that selection can certify (Figure 6b).

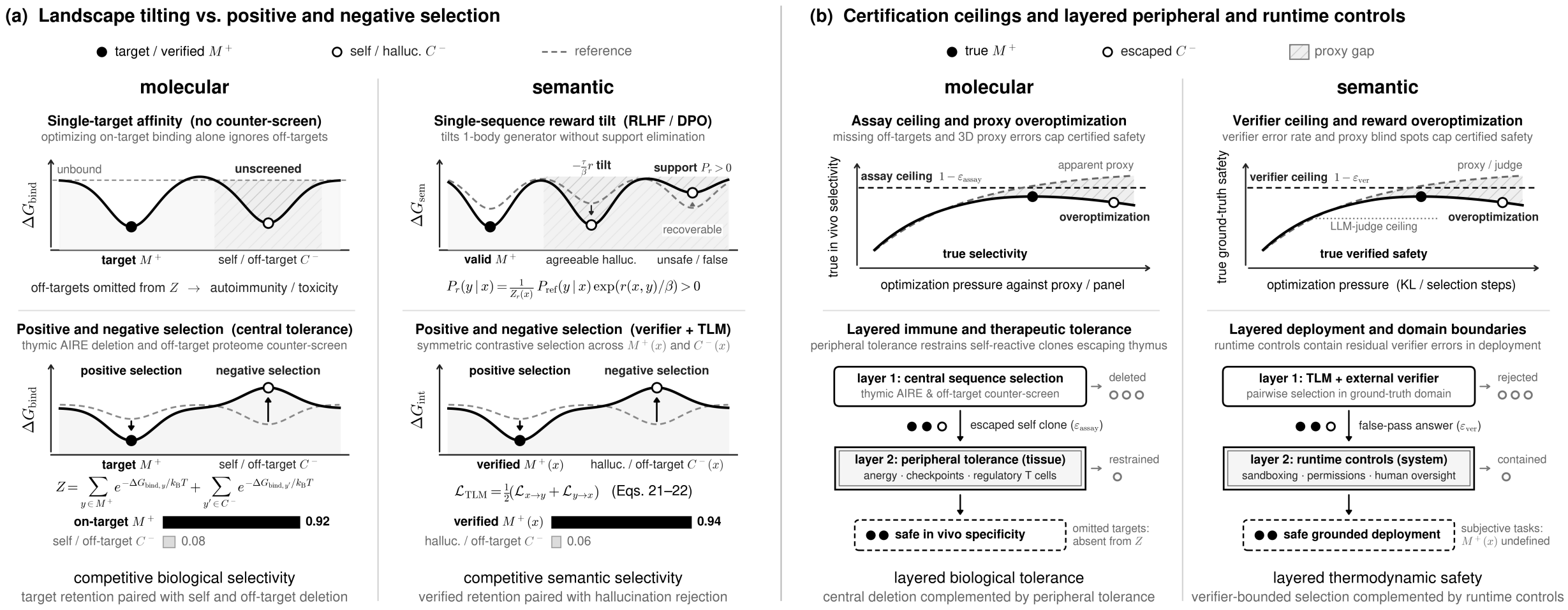

**Figure 6 | Landscape tilting versus positive and negative selection, certification ceilings, and layered safety controls across molecular and semantic systems. (a)** Optimizing single-target binding free energy ($\Delta G_{\text{bind}}$) without counter-screening omits self-antigens and off-target proteins ($C^-$, open circles) from the partition function $Z$, risking autoimmunity or toxicity (top left), just as reward alignment (RLHF/DPO, Eq. 30) tilts a single-sequence reference landscape $P_{\text{ref}}(y \mid x)$ by $-(\tau / \beta)\, r(x, y)$, lowering the free energy of fluent, agreeable hallucinations while leaving unsafe or false outputs strictly in support ($P_r(y \mid x) > 0$; top right). Central immune tolerance (including thymic AIRE presentation) and proteome counter-screening pair positive selection for cognate targets ($M^+$, filled circles) with negative selection against self and off-target competitors ($C^-$) in $Z$ (bottom left), mirrored by a verifier-coupled TLM trained under symmetric macrostate InfoNCE ($\mathcal{L}_{\text{TLM}}$, Eqs. 21 and 22) across verified answers $M^+(x)$ and hallucinations or off-target pairs $C^-(x)$ (bottom right). **(b)** Certified selectivity and safety are bounded above by the assay or orthogonal verifier ceiling ($1 - \varepsilon_{\text{assay}}$ or $1 - \varepsilon_{\text{ver}}$, and the lower distillation ceiling under a same-class LLM judge), while excessive optimization pressure against an incomplete panel or imperfect proxy drives candidates into proxy false-positive regions (overoptimization, hatched proxy gap; top). Because central deletion and verifier-gated sequence selection have non-zero escape rates ($\varepsilon_{\text{assay}}$ and $\varepsilon_{\text{ver}}$), complete biological and deployment safety pairs layer-1 sequence selection with layer-2 peripheral tolerance in tissue (clonal anergy, co-inhibitory checkpoints, regulatory T cells) or system-level

runtime controls (execution sandboxing, action permissions, human oversight), while unscreened off-targets remain absent from $Z$ and subjective tasks lack a defined $M^+(x)$ (bottom).

## 6.2 Reward alignment as a tilt of the single-sequence landscape

Standard alignment procedures for LLMs, including reinforcement learning from human feedback (RLHF)[47,48,98], the RL stage of Constitutional AI (RLAIF)[99], and direct preference optimization (DPO)[50], maximize expected reward $r(x, y)$ on single-sequence generations subject to a Kullback-Leibler divergence penalty of strength $\beta > 0$ from a pretrained reference policy $P_{\mathrm{ref}}(y \mid x)$. The closed-form stationary distribution of this objective is[49,50]:

$$P_r(y \mid x) = \frac{P_{\mathrm{ref}}(y \mid x)\, \exp(r(x,y) / \beta)}{Z_r(x)} \tag{30}$$

where $Z_r(x) = \sum_y P_{\mathrm{ref}}(y \mid x) \exp(r(x, y) / \beta)$. Taking $-\tau \ln P_r(y \mid x)$ via Eq. 3 shows that reward alignment subtracts $(\tau / \beta)\, r(x, y)$ from the single-sequence conditional free-energy landscape of $P_{\mathrm{ref}}$ up to the offset $\tau \ln Z_r(x)$. At inference, the aligned model remains a single-stream autoregressive generator (Eq. 4) that samples tokens sequentially without normalizing over an explicit pool of competing complete answers and without bidirectional competition across off-target prompts.

Two thermodynamic consequences follow directly from Eq. 30. First, whenever the reward model $r(x, y)$ is fit to human or LLM preference ratings rather than an external ground-truth verifier, tilting the landscape lowers the free energy of fluent, confident, and agreeable strings regardless of whether they belong to $M^+(x)$, reinforcing surface plausibility rather than semantic specificity[53]. Second, because $\exp(r(x, y) / \beta)$ is strictly positive for every finite reward, $P_r(y \mid x)$ remains strictly positive for every string to which $P_{\mathrm{ref}}(y \mid x)$ assigned nonzero probability. Tilting a single-sequence proposal landscape attenuates undesired or unsafe behaviors on typical inputs without eliminating them from the support of the generator, allowing adversarial prompts or distributional shifts to recover them[51] (Figure 6a).

## 6.3 Positive and negative selection in TLMs and verifier error ceilings

Training a TLM coupled to an external verifier replaces a single-sequence reward tilt with explicit positive and negative selection across competing candidates and off-target contexts (Figure 6a). In the symmetric contrastive objective (Eqs. 21 and 22), positive selection pulls verified correct responses $y \in M^+(x)$ to lower pairwise free energy, while negative selection pushes verified hallucinations $y' \in C^-(x)$ and off-target pairings ($x' \neq x$) to higher free energy, mirroring target retention and self-antigen or off-target counter-selection in adaptive immunity and drug discovery (Section 6.1). Because finite-temperature Boltzmann selection (Eq. 16) and decoding (Eq. 23) likewise assign nonzero weight across finite scores, hard rejection of failing outputs comes from gating on the external verifier rather than softmax normalization alone. Three quantitative bounds govern what this selection layer can certify. First, certified safety is bounded above by the false-pass and false-negative rates of the external verifier (Section 5.3) and covers only failure modes represented in the negative pool $C^-(x)$. Second, substituting a same-class LLM judge for an orthogonal verifier reintroduces shared single-sequence blind spots, turning safety supervision into correlated distillation. Third, applying excessive optimization pressure against any learned or imperfect proxy verifier drives candidates into false-positive regions of the proxy rather than true members of $M^+(x)$, reproducing reward overoptimization[52] (Figure 6b).

Finally, adaptive immunity illustrates why positive and negative sequence selection, although necessary, is not sufficient on its own for complete system safety. Evolution has produced remarkable molecular specificity across BCRs and TCRs, yet central positive and negative selection never deletes every self-reactive receptor; preventing autoimmunity in vivo additionally requires peripheral tolerance layers, such as clonal anergy, co-inhibitory checkpoints, and regulatory T cells, that govern cellular activation and effector action in tissue context[96,97]. By the same token, TLMs address the binding specificity of candidate answers to ground-truth specifications and do not by themselves solve all safety challenges: safe deployment in multi-step or agentic workflows also requires system-level runtime controls, execution sandboxing, action permissions, and human oversight beyond pairwise sequence selection (Figure 6b). Moreover, in open-ended domains of value judgment, policy, or subjective preference where no stationary external verifier exists (Section 4.1), neither $M^+(x)$ nor verifiable thermodynamic safety is defined, and alignment reflects the consensus of chosen raters rather than grounded truth[53].

# 7 Exact, assumed, and open: the computational program

## 7.1 Exact algebraic identities versus domain assumptions

An experimental binding measurement rests on statements of three distinct kinds: that $\Delta G_{\text{bind}} = k_{\text{B}}T \ln(K_d / c^\circ)$ relative to standard concentration $c^\circ$, which is exact algebra; that the molecular complex had reached equilibrium when the measurement was taken, which is a domain assumption that the algebra requires but does not establish; and whether association equilibrated within the instrument's timescale, which is an open empirical question settled only by making a kinetic control measurement. Because Eq. 2 converts any normalized probability vector into numbers with the dimensions of $\tau$, a violated assumption never announces itself through an algebraic error; instead, the model quietly estimates a different quantity than semantic specificity.

The derivation of Sections 2 to 6 divides into the same three statuses (Table 3). Six steps hold identically by algebra for any probability distribution or score function: Boltzmann inversion with ensemble reference energy $F$ and its cancellation within a fixed pool (Eqs. 1 and 2); autoregressive chain-rule factorization into an additive cross-entropy free energy (Eqs. 4 and 6); uniqueness of the convergence equation under Luce's choice axiom and translation invariance (Eq. 9 and Note S1); equivalence of pairwise interaction free energy and negative scaled PMI under a normalized joint distribution (Eqs. 12 and 13); invariance of the pool partition function $Z(x)$ when verified answers are aggregated into a positive macrostate $M^+(x)$ (Eqs. 17 and 19); and the closed-form single-sequence landscape tilt of KL-penalized reward alignment (Eq. 30). Eight conditions state testable assumptions about the domain, candidate pool, verifier, or training sample, and three structural questions remain open until measured on a concrete domain.

**Table 3 | Dependency ledger of computational thermodynamics for language.** Exact steps follow by algebra; assumed conditions state empirical properties required to interpret model outputs as semantic specificity; open questions have defined measurements whose outcomes are domain properties rather than theoretical priors.

| Step, condition, or question | Status | Consequence if violated or unresolved | Diagnostic control or measurement |
| --- | --- | --- | --- |
| Boltzmann inversion and cancellation of reference energy F within one pool (Eqs. 1 and 2) | exact | not applicable (algebraic identity) | not applicable |
| Autoregressive chain-rule factorization into additive cross-entropy free energy (Eqs. 4 and 6) | exact | not applicable (algebraic identity) | not applicable |
| Uniqueness of the convergence equation (softmax) under Luce's axiom and translation invariance (Eq. 9; Note S1) | exact | not applicable (algebraic identity) | not applicable |
| Equivalence of $\Delta G_{\text{int}}(x, y)$ and $-\tau$ PMI$(x, y)$ under a joint distribution (Eqs. 12 and 13) | exact | not applicable (algebraic identity) | not applicable |
| Macrostate aggregation over $M^+(x)$ and partition-function invariance (Eqs. 17 and 19) | exact | not applicable (algebraic identity) | not applicable |
| Reward alignment as a single-sequence landscape tilt without support elimination (Eq. 30) | exact | not applicable (algebraic identity) | not applicable |
| Stationary ground-truth semantic landscape (Section 4.1) | assumed | fitted scores reflect corpus frequency or rater consensus rather than correctness; fluent strings rank above true ones | agreement across independent verifiers or fresh test inputs that converges as coverage increases |
| Certified presence of a valid answer in the candidate pool ($M^+(x) \neq \emptyset$; Section 4.1) | assumed | selection normalizes over failing candidates only and selects the least implausible error | reference-solution certification per problem before training or evaluation |
| Informative failing competitors in $C^-(x)$ (Eqs. 20 and 21) | assumed | Boltzmann weights of negatives vanish, gradients approach zero, and surface fluency is not separated from correctness | denominator weight share of top failing competitors; lineage-matched same-problem negative evaluation |
| Equivalence basin $M^+(x)$ drawn at functional grain (Section 3.4) | assumed | too fine: valid equivalents compete against each other; too coarse: non-equivalent answers merge | within-basin perplexity $\Omega_{\text{eff}}$ (Eq. 18) alongside multi-positive vs. single-positive ablation |
| Orthogonal external verifier defining basin membership (Sections 4.4 and 5.3) | assumed | selector inherits verifier false positives up to the verifier ceiling; same-class LLM judges collapse to distillation | fresh-input verifier adjudication and rank correlation of errors across failing candidates |
| Edit-distance and lineage balance across mutational strata (Eq. 26; Section 5.4) | assumed | selector learns edit count or prompt provenance shortcuts rather than semantic specificity | edit-distance-only baseline and accuracy stratified by edit distance d and clonal lineage |
| Non-circular candidate sampling across iterative rounds (Eq. 29; Section 5.4) | assumed | model improves on its own selected subset while degrading or stagnating on the full space | generalization gap $\delta_n$ between reserved random stratum $R_n$ and active set $A_n$ |
| Masked pseudo-likelihood standing in for a normalized string joint (Eq. 8; Note S3) | assumed | local mutation differences hold, but exponentiated string weights do not form an exact basin partition function | side-by-side ranking and calibration of masked PLL against autoregressive log-probability (Note S3) |
| Effective rank of the domain interaction matrix (Section 3.3) | open | determines whether pooled dual-tower cosine suffices or token-level cross-attention is required | singular-value spectrum of the empirical interaction matrix and dual-tower vs. cross-attention ablation |
| Scaling with problem diversity versus per-problem verified-solution volume and $\lvert C^- \rvert$ (Sections 4.1 and 4.4) | open | determines experimental budget allocation between new problems, additional verified solutions per problem, and negative pool size | two-dimensional diversity-by-volume scaling grid and competitor-pool ablation |
| Functional form of specificity and synthesis scaling laws (Section 4.4) | open | determines whether complete derived TLM components alter scaling exponents/forms or multiplicative constants | out-of-sample fit comparison across power-law, logarithmic, and saturating-exponential forms |

## 7.2 Diagnostic controls and failure modes

A limitation bounds performance within a valid measurement, such as finite competitor pool size $|C^-(x)|$ or verifier cost, whereas a failure mode causes a benchmark to return high numerical scores that do not reflect two-body specificity. Independent audits of multi-domain molecular SFM benchmarks demonstrated how easily high apparent discrimination can arise from validation-split degeneracies, homologous or functional target leakage across splits, and nominal threshold artifacts unless audited explicitly[6,21]. Enforcing rigorous split and baseline hygiene before training is therefore mandatory in any TLM campaign. Held-out queries must be separated from training queries not only by surface text deduplication and embedding clustering, but also by functional cross-testing so that near-identical specifications whose reference solutions cross-verify are grouped into the same split. Within mutational benchmarks, positive and negative variants must be balanced across edit distances $d(y, y_{\mathrm{ref}})$ (Eq. 26) and evaluated alongside a distance-only baseline, and iterative campaigns must hold out an untouched random stratum $R_n$ (Eq. 29).

Two architectural controls separate genuine pairwise semantic specificity from single-sequence artifacts (**Table 3**). First, a one-body candidate-only baseline ($\Delta G_{\mathrm{sem}}(y)$ or a head reading $y$ without $x$) must be evaluated on every task: within one problem, candidate-only features can exploit syntax errors or code style to achieve above-chance discrimination while collapsing to random chance on reverse target deconvolution ($y \rightarrow x$) and unrelated-target controls. Second, evaluating same-problem passing and failing candidates matched within the same generator or clonal lineage removes prompt-origin cues that allow single-sequence conditional scores to separate candidates across different problems while failing within a single problem. Preceding all model evaluation, adjudicating verifier verdicts against an independent route or freshly generated test inputs measures the verifier's false-pass rate directly, establishing the certification ceiling of Section 5.3 before verifier calls are spent at scale.

### 7.3 Empirical measurements specified by the theory

Molecular Recognition Computing (MRC) prescribed a derived architecture and measurement suite that subsequent SFM studies executed empirically across multiple molecular domains[5,6,20]. Sections 2 to 6 stand in the same relation to Table 4, which specifies sixteen domain-general measurements that test every assumption, derived component, and open scaling question of a TLM without reporting empirical results in this theoretical work. Programming, formal mathematics, and quantitative scientific modeling satisfy both domain conditions of Section 4.1 immediately: an executable compiler and test suite or formal proof kernel provides a fast, stationary external verifier, while open-weight LLMs and targeted mutational operators generate controllable pools of passing solutions, hard negatives (hallucinations), and distance-stratified variants.

**Table 4 | Empirical measurement program specified by computational thermodynamics for any licensed semantic domain.** Measurements are ordered so that domain licensing and verifier error ceilings precede screening, scaling, safety, and generative synthesis claims.

| Measurement | Quantity reported and control | Tests claims of |
| --- | --- | --- |
| 1. Domain licensing and certified presence | Fraction of problems with a verified reference solution in $M^{+}(x)$ and functional cross-verification audit across train/test splits | Sections 4.1 and 7.2 |
| 2. Verifier false-pass ceiling | False-pass rate of public/nominal verifiers adjudicated against independent fresh test inputs before and after verifier strengthening | Sections 4.2, 5.3, and 6.3 |
| 3. Proposal repertoire and macrostate diversity | Pass-rate distribution, distinct solution lineages (clonotypes), and within-basin perplexity $\Omega_{\mathrm{eff}}$ (Eq. 18) across LLM proposals | Sections 2.4 and 3.4 |
| 4. Single-site semantic mutational scan | Verifier survival across exhaustive single-token and typed semantic edits (Eq. 25), partitioning sites into essential, mutable interface, and neutral classes | Sections 5.1 and 5.4 |
| 5. Combinatorial mutational library | Binder retention across multi-edit distances d (Eq. 26) under DMS-guided interface mutagenesis versus random mutagenesis, paired with a distance-only baseline | Sections 5.1, 5.4, and 7.2 |
| 6. Pairwise epistasis (double-mutant cycles) | Distribution of closure defects $\varepsilon_{ab}$ (Eq. 14) across paired tolerant edits relative to additive nulls | Sections 3.2 and 5.1 |
| 7. One-body LLM vs. two-body TLM specificity | Bidirectional retrieval (x → y and y → x) and within-problem discrimination (all failing and lineage-matched) comparing 1-body LLM log-likelihood/PMI against TLM | Sections 2.4, 3.2, and 4.3 |
| 8. Objective and derived-component ablations | Change in local specificity and global target deconvolution under unverified objectives (CLIP-, CLM-, JEPA-, EBT-like) and single-component deletions of Table 1 (including learned vs. fixed $\tau$ and candidate-only control), plus calibration of $\tau$ against held-out verifier verdicts | Sections 4.3, 4.4, and Table 1 |
| 9. Interaction rank and encoder capacity | Singular-value spectrum of the empirical interaction matrix, pooled dual-tower vs. cross-attention comparison, and frozen LLM backbone size sweep | Sections 3.3 and 4.3 |
| 10. Problem-diversity vs. verified-solution-volume scaling | Two-dimensional scaling surface across distinct training problems and verified solutions per problem, plus leave-one-rung-out comparison of power-law, log, and saturating-exponential curve forms | Sections 4.4 and 7.1 |
| 11. Virtual screening enrichment | Verifier calls to first verified solution, hit rate at first call, and prevalence-invariant $\mathrm{LR}_{+}$ (Eq. 27) projected into rare-solution regimes | Section 5.4 |
| 12. Filter orthogonality and LLM-judge cascades | Error correlation across verified failing candidates, compounded $\mathrm{LR}_{+,1\wedge2}$ (Eq. 28) with execution checks, and frontier judge call reduction under TLM pre-screening | Sections 5.3 and 5.4 |
| 13. Zero-shot mutational tolerance readout | Discrimination of surviving vs. failing single-site and combinatorial edits by TLM $\Delta\Delta G_{\mathrm{sem}}$ (Eq. 25) versus 1-body LLM log-likelihood | Sections 2.3, 5.4, and 7.2 |
| 14. Fine-grained failure localization and off-target cross-reactivity | Per-constraint (epitope-level) failure prediction on broken variants and cross-reactivity ranking across neighboring specifications versus unrelated controls | Sections 5.4 and 6.3 |
| 15. Target-conditioned generative synthesis | Verified pass rate, novelty relative to training positives, unrelated-target specificity control, training FLOPs, and verified solutions per GPU-second of a cross-attentive TLM decoder (Eq. 23) | Sections 4.3 and 5.4 |
| 16. Iterative loop and proxy-pressure controls | Reserved-stratum generalization gap $\delta_n$ (Eq. 29), held-out verifier accuracy under increasing optimization pressure, and masked PLL vs. autoregressive scoring (Note S3) | Sections 5.4, 6.3, and Note S3 |

The measurements in **Table 4** follow a strict logical order: domain licensing and verifier error rates (Rows 1 and 2) anchor the reference state and upper ceiling for every downstream claim, mutational scans and ablations (Rows 3 to 9) test whether all derived components of **Table 1** are required to separate pairwise specificity from single-sequence plausibility, and scaling, screening, safety, and synthesis experiments (Rows 10 to 16) quantify operational utility. In particular, Row 10 directly tests how semantic specificity scales along two orthogonal data axes, distinct verified problems versus verified solutions per problem, and whether finite-dimensional interaction estimation bends power-law scaling curves toward saturation as domain coverage grows. Every outcome of **Table 4** is informative: an ablation that leaves specificity unchanged refutes the necessity of that component in the tested domain, whereas failure of the licensing and verifier preconditions in Rows 1 and 2 withdraws the equilibrium formulation from that domain altogether.

# 8 Conclusion

Thermodynamics, information theory, choice theory, and deep learning share one mathematical foundation: maximizing Shannon entropy at a fixed mean energy and enforcing Luce's independence of irrelevant alternatives with translation invariance both yield the Boltzmann distribution, implemented throughout modern neural networks as softmax attention. Applying computational thermodynamics to sequence modeling separates two regimes that single-model views conflate. Pretraining a PLM or an LLM by token prediction fits a single-sequence energy landscape from database frequencies, producing a proposal generator of plausible sequences that evaluates each candidate in isolation without a partner.

Selecting which molecule binds a target or which answer satisfies a question is a two-body operation governed by pairwise interaction free energy and normalized across competing candidates by the convergence equation.

Requiring selection under competition and uncertainty prescribes a single neural architecture across molecular recognition and meaning, previously realized as the Specificity Foundation Model (SFM) for molecular specificity and derived here as the Thermodynamic Language Model (TLM) for semantic specificity. Frozen pretrained sequence models supply single-sequence representations; a contrastive encoder computes pairwise interaction energies by scaled dot-product attention and learns bidirectional competitive selection via symmetric InfoNCE over verified equivalence basins while converting LLM hallucinations into informative hard negatives; and a cross-attentive generative decoder synthesizes candidates conditioned on the target representation. Carrying directed evolution and deep mutational learning from molecular engineering to formal and scientific domains defines semantic engineering, uniting proposal generators, orthogonal external verifiers, and TLMs within one experimental and computational loop.

The same derivation fixes the boundaries of the framework. Thermodynamic selection applies to domains with ground truth, which provides a stationary semantic landscape where competing candidates can be generated and externally verified, including code, mathematics, physics, chemistry, biology, and the engineering sciences, and makes no claim over matters of subjective preference. Within grounded domains, positive selection for verified answers and negative selection against hallucinations and off-target pairings replace uncalibrated single-sequence reward tilts, while remaining bounded above by the error rate of the verifier and complemented in deployment by peripheral runtime controls analogous to peripheral immune tolerance. Tables 3 and 4 state the exact identities, testable assumptions, and empirical measurements that put this framework to proof.

## Acknowledgments

We thank Evangelos Stamkopoulos, Théo Schifferli and Thomas Bikias for valuable feedback and discussions on the manuscript.

## Computational Disclosures

This manuscript was drafted with LLM-assistance as one-body proposal generators for text, equations, figures/tables, citations, and non-orthogonal auditing using Claude (Anthropic), ChatGPT (OpenAI), and Gemini (Google) models, with humans acting as verifier for every step. Microsoft Word and Google Docs were used for final manuscript formatting and compilation.

# Supplementary Information

## Supplementary Note S1

## Notation and uniqueness of the convergence equation

Section 3.1 states that the normalized exponential (Eq. 9) is the unique selection function mapping unrestricted real compatibility scores $(s_1, \ldots, s_M) \in \mathbb{R}^M$ ($M \geq 2$) to probabilities $P(j)$ under six conditions: positivity ($P(j) > 0$), normalization ($\sum_j P(j) = 1$), unrestricted real domain ($s_j \in \mathbb{R}$), strict rank preservation ($s_a > s_b \Rightarrow P(a) > P(b)$), Luce's independence of irrelevant alternatives (IIA), and translation invariance so that adding a shared reference offset $c \in \mathbb{R}$ to every score leaves selection probabilities unchanged[5,7,100]. In Methods for Molecular Recognition Computing[5], IIA and translation invariance were stated together as one difference-ratio axiom, yielding five axioms rather than six separate conditions. Briefly, IIA requires the odds ratio $P(a) / P(b)$ between any two candidates $a$ and $b$ to be independent of any third candidate's score, which implies the existence of a strictly positive, strictly increasing weight function $g: \mathbb{R} \rightarrow \mathbb{R}_+$ such that $P(j) = g(s_j) / \sum_i g(s_i)$. Because only score differences carry physical or statistical meaning (Section 2.1), shifting all scores by $c$ preserves the odds ratio:

$$\frac{g(s_a + c)}{g(s_b + c)} = \frac{g(s_a)}{g(s_b)} \tag{S1}$$

Setting $s_b = 0$ and defining $h(u) = g(u) / g(0) > 0$ gives Cauchy's exponential functional equation $h(s_a + c) = h(s_a)\, h(c)$ for all $s_a, c \in \mathbb{R}$, so $\psi(u) = \ln h(u)$ satisfies $\psi(s_a + c) = \psi(s_a) + \psi(c)$. By monotonicity from strict rank preservation, the unique solution is linear, $\psi(u) = u / \tau$ with $\tau > 0$, giving $g(s) = g(0) \exp(s / \tau)$ where $g(0)$ cancels upon normalization:

$$P(j) = \frac{\exp(s_j / \tau)}{\sum_{i=1}^{M} \exp(s_i / \tau)} \tag{S2}$$

recovering Eq. 9 uniquely. By contrast, normalizing independent binary sigmoids $\sigma(s_j) = 1 / (1 + \exp(-s_j))$ by their sum yields relative odds $\sigma(s_a) / \sigma(s_b) = (1 + \exp(-s_b)) / (1 + \exp(-s_a))$, which varies when a shared offset $c$ is added to both scores and therefore depends on an arbitrary zero point rather than solely on $s_a - s_b$. Tables S1 and S2 list all mathematical symbols and technical terms used across the manuscript in order of appearance.

**Table S1 | Mathematical symbols used in this paper, listed in order of first appearance.**

| Symbol | Meaning | Introduced |
| --- | --- | --- |
| $G$, $G_i$ | Gibbs free energy of a microstate at constant temperature and pressure | Section 2.1; Eq. 1 |
| $k_{\mathrm{B}}$, $T$ | Boltzmann's constant and absolute physical temperature | Section 2.1; Eq. 1 |
| $Z$, $Z(x)$ | Partition function summing Boltzmann weights across all candidates in an ensemble or pool | Sections 2.1 and 3.1; Eqs. 1 and 10 |
| $F$ | Ensemble or pool reference free energy, equal to $-k_{\mathrm{B}}T \ln Z$ (or $-\tau \ln Z$) | Section 2.1; Eq. 2 |
| $\tau$ | Positive scale parameter setting the unit of statistical or semantic free energy | Section 2.1; Eq. 3 |
| $\theta$, $\varphi$ | Trainable neural network parameters (encoder/language model and generative decoder) | Sections 2.1 and 4.3; Eqs. 3 and 23 |
| $x$, $y$ | Single sequence, or a target query x paired with a candidate response y | Sections 2.1 and 3.1 |
| $\Delta G_{\mathrm{sem}}(x)$ | Single-sequence (one-body) semantic free energy assigned by a normalized sequence model | Section 2.1; Eqs. 3 and 6 |
| $V$, $V'$, EOS | Token vocabulary, extended vocabulary, and terminal end-of-sequence token | Section 2.2; Eqs. 4 and 5 |
| $x_{<t}$, $x_{\neg i}$ | Prefix preceding position t, and bidirectional context excluding masked position i | Sections 2.2 and 2.3; Eqs. 4 and 7 |
| $\ell_t$, $\mathscr{L}_{\text{AR}}$ | Token logit score and autoregressive sequence cross-entropy loss | Section 2.2; Eqs. 5 and 6 |
| $\Delta G_{\text{PLL}}(x)$ | Pseudo-log-likelihood energy of a complete string under a masked language model | Section 2.3; Eq. 8 |
| $s_j$, $s_\theta(x, y)$ | Unscaled compatibility score, equal to $-\Delta G_{\text{int}}(x, y)$ and bounded on $[-1, 1]$ when unit-normalized | Sections 3.1, 3.3, and 4.3; Eqs. 9, 15, and 21 |
| $\Delta G_{\text{sem}}(x, y)$ | Pairwise semantic free energy of a query-candidate complex | Sections 3.1 and 3.2; Eqs. 10 and 12 |
| $\Delta G_{\text{bind}}$, $\Delta G_{\text{int}}$ | Molecular binding free energy and pairwise semantic interaction free energy | Section 3.2; Eqs. 11 to 13 |
| $\varepsilon_{ab}$ | Pairwise epistatic coupling in a four-state double-mutant cycle | Section 3.2; Eq. 14 |
| $q_x$, $k_y$, $d$ | Projected query and key contact vectors in shared d-dimensional interaction space | Section 3.3; Eqs. 15 and 16 |
| $z_{x\mid y}$, $H_x$ | Partner-conditioned representation and unpooled query token states for decoder cross-attention | Sections 3.3 and 4.3; Eq. 23 |
| $M$, $M^+(x)$ | A semantic macrostate (equivalence basin), and the verified positive basin for query x | Section 3.4; Eqs. 17 and 19 |
| $\Delta G_M(x)$, $\Omega_{\text{eff}}$ | Macrostate free energy and within-basin perplexity (effective realization count) | Section 3.4; Eqs. 17 and 18 |
| $C^-(x)$, $\rho(y \mid x)$ | Sampled pool of verified failing competitors and its proposal distribution | Sections 4.1 and 4.3; Eqs. 20 and 21 |
| $\mathscr{L}_{x \to y}$, $\mathscr{L}_{\text{TLM}}$ | Directional macrostate InfoNCE loss and symmetric bidirectional TLM contrastive loss | Section 4.3; Eqs. 21 and 22 |
| $f_{\text{sel}}$, $f_{\text{ref}}$ | Selected and reference variant frequencies in a deep mutational scan | Section 5.1; Eq. 24 |
| $y^{(i \to v)}$, $\Delta\Delta G_{\text{sem}}$ | Single-edit perturbation of a verified reference answer and its semantic free-energy change | Section 5.4; Eq. 25 |
| $d(y, y_{\text{ref}})$ | Position-level Hamming edit distance from a verified reference solution | Section 5.4; Eq. 26 |
| $\text{LR}_+$, $\text{LR}_{+,1\wedge 2}$ | Prevalence-invariant positive likelihood ratio of a single filter or two-filter cascade | Section 5.4; Eqs. 27 and 28 |
| $A_n$, $R_n$, $\delta_n$ | Model-selected set, reserved random stratum, and their accuracy difference in round n | Section 5.4; Eq. 29 |
| $P_{\text{ref}}$, $r$, $\beta$, $P_r$ | Reference generator, scalar reward, KL-penalty weight, and reward-tilted policy | Section 6.2; Eq. 30 |

**Table S2 | Core terminology of computational thermodynamics for molecular and semantic specificity.**

| Term | Definition | Introduced |
|---|---|---|
| computational thermodynamics | Framework in which the domain defines the problem, thermodynamics and statistical mechanics provide the mathematical equations, and a neural network estimates their parameters | Abstract; Section 1 |
| single-sequence energy landscape | One-body free-energy surface over isolated sequences fitted by token-prediction models from database frequencies | Abstract; Section 2 |
| proposal generator | Process (such as a pretrained LLM, PLM, mutational operator, or human) that proposes plausible candidate sequences | Abstract; Section 2.4 |
| convergence equation | Shared normalized exponential form uniting the Boltzmann distribution and temperature-scaled softmax | Section 3.1; Eq. 9 |
| molecular specificity | Selection of a binding partner under competition and thermal uncertainty across a candidate pool | Abstract; Section 1 |
| semantic specificity | Selection of a verified correct answer to a query under competition and uncertainty; proposed operational definition of intelligence | Abstract; Sections 1 and 4.2 |
| semantic microstate and complex | One complete string (answer, proof, program), and a query paired with one candidate response | Sections 2.1 and 3.1 |
| semantic macrostate (basin) | Set of distinct strings satisfying the external verifier as equivalent realizations of one correct answer | Section 3.4; Eqs. 17 to 19 |
| LLM hallucination | High-probability false positive of a single-sequence landscape: a fluent string with low one-body free energy that fails external verification and serves as an informative hard negative | Sections 4.1 and 4.3 |
| Specificity Foundation Model (SFM) | Derived contrastive encoder and cross-attentive generative decoder architecture for molecular recognition | Abstract; Sections 1 and 4.3 |
| Thermodynamic Language Model (TLM) | Derived contrastive encoder and cross-attentive generative decoder architecture for semantic specificity | Abstract; Sections 1 and 4.3 |
| semantic engineering | Directed-evolution workflow pairing a proposal generator, an external verifier, and a TLM to generate verified data, select candidates, and synthesize solutions | Abstract; Section 5.2 |
| semantic mutational learning | Mapping single-edit tolerance and training a TLM across distance-balanced combinatorial libraries of verified positives and negatives | Section 5.4; Eqs. 25 and 26 |
| teacher-student distillation | Supervising a selector with a same-class LLM judge whose shared single-sequence priors correlate hallucination errors | Section 5.3 |

# Supplementary Note S2

## Domain assumptions, database frequencies, and calibration of τ

Sections 2.1 and 2.4 defer to this note the distinction between exact algebraic identities and the domain assumptions required to interpret sequence-model probabilities as statements about function or correctness. In biological sequence databases (Section 2.4), reading observed sequence frequencies as records of functional selection relies on a known causal link: natural proteins and nucleic acids appear in genomic repositories because organisms carrying them survived and reproduced, coupling sequence retention to folding stability and biochemical function. In text and code corpora, strings enter the database because authors wrote them, repositories retained them, and crawlers or curators indexed them. Those processes select strongly for fluency, convention, and syntactic well-formedness, and select for factual or logical correctness unevenly across sources.

Two distinct assumptions govern when free energies estimated on text speak about correctness rather than corpus convention (Table S3). The first is ground-truth selection: an external verifier exists whose criterion separates correct realizations $M^+(x)$ from fluent errors $C^-(x)$. The second is stationarity: the ground-truth relationship evaluated at test time is invariant and matches the relationship certified during training (Section 4.1). All algebraic equations of Sections 2 and 3 remain exact descriptions of the model's own distribution even when both assumptions fail, but their outputs then describe corpus or rater habits rather than correctness.

**Table S3 | Statements assumed and explicitly not assumed when applying computational thermodynamics to language.**

| Statement | Status in this framework | What depends on it |
|---|---|---|
| An external verifier defines stationary membership in $M^+(x)$ | assumed (Section 4.1; Table 3) | Every interpretation of TLM scores as semantic specificity rather than corpus or rater preference; none of the algebra of Eqs. 1 to 19 |
| Training and held-out problems are governed by the same stationary verifier rules | assumed (Table 3) | Out-of-distribution generalization to unseen problem clusters and mutational variants (Sections 5.4 and 7.2) |
| Scale parameter $\tau > 0$ is a single positive scalar shared across all candidates in a pool | assumed and enforced by construction | Uniqueness of the convergence equation (Eq. 9; Note S1) and exact cancellation of pool offset F in differences (Eqs. 2 and 25) |
| Scale parameter $\tau$ is a physical temperature and $\Delta G_{\text{sem}}$ has units of kcal/mol | not assumed | Nothing in this paper; semantic free energies are dimensionless up to the fitted scale τ |
| A text or code corpus is a physical system at thermal equilibrium | not assumed | Nothing in this paper; Boltzmann selection follows from Jaynes's maximum-entropy inference, Luce's axiom, and translation invariance under Section 4.1 |
| Semantic free energies from two separately trained models share the same unit | not assumed (false in general) | Direct comparison of raw energy magnitudes across models with different fitted τ; rankings and AUCs within one pool are invariant |
| Raw semantic free energies against two different questions are directly comparable | not assumed (false without calibration) | Cross-question comparison of unnormalized scores because F(x) differs across pools (Section 2.1); unit-norm cosines and bidirectional InfoNCE calibrate across questions |

One measurement asymmetry separates molecular recognition from semantic specificity even when every assumption in Table S3 holds. Isothermal titration calorimetry and surface plasmon resonance measure physical binding free energies directly in kilocalories per mole without invoking any neural model, allowing an SFM's predicted scores to be regressed[5,6] directly against physical $\Delta G_{\text{bind}}$. Semantic specificity has no calorimeter: an external verifier returns binary or per-constraint verdicts rather than continuous energy values, so $\tau$ remains a statistical scale parameter identified by bounding compatibility scores on $[-1, 1]$ and calibrated against held-out verifier verdicts (Table 4, Row 8).

## Supplementary Note S3
## Pseudo-likelihood and the implicit joint distribution

Section 2.3 defines the pseudo-log-likelihood energy $\Delta G_{\text{PLL}}(x)$ of a masked language model (Eq. 8) and records its use as a whole-sequence energy as an approximation in Table 3. Pseudo-likelihood was introduced in spatial statistics for lattice systems whose global partition function is intractable while local site conditionals given surrounding neighbors are computable[55]. A masked language model produces exactly this collection of separately normalized position conditionals $P_\theta(x_i \mid x_{\neg i})$ (Eq. 7). Although a masked network implicitly defines a Markov random field over sequences that can be sampled by Gibbs or Metropolis-Hastings schemes[56,58], the sum of negative log-conditionals in Eq. 8 is not the negative log-probability of that implicit joint distribution:

$$\sum_x \exp(-\Delta G_{\text{PLL}}(x) / \tau) = \sum_x \prod_{i=1}^{L} P_\theta(x_i \mid x_{\neg i}) \neq 1 \tag{S3}$$

Equation S3 pinpoints both what masked pseudo-likelihood preserves and where it breaks down. Single-site mutational differences $\Delta\Delta G(i \rightarrow v)$ in fixed context $x_{\neg \text{i}}$ are exact[59] because both alleles share the identical position normalizer in Eq. 7, and $\Delta G_{\text{PLL}}(x)$ orders complete candidate strings monotonically enough for rescoring[57]. However, because $\exp(-\Delta G_{\text{PLL}}(x) / \tau)$ is an unnormalized product of local conditionals whose context-dependent offsets vary with sequence length and composition, summing exponentiated PLL energies across multiple strings in a macrostate basin (Eq. 17) sums uncalibrated pseudo-weights rather than true probabilities. Note that when a TLM uses a masked or autoregressive model strictly as a frozen feature extractor beneath unit-normalized projection heads trained with InfoNCE (Section 4.3), Eq. 21 re-normalizes compatibility scores directly over the competitor pool and avoids Eq. S3 altogether. Measuring the standalone cost of Eq. S3 on one-body string scoring compares masked PLL (Eq. 8) and autoregressive log-likelihood (Eq. 6) across identical candidate pools, ideally alongside a backbone trained under both objectives to separate factorization effects from pretraining differences (Table 4, Row 16).